\documentclass[aps,prd,10pt,twocolumn,preprintnumbers,nofootinbib,superscriptaddress,longbibliography]{revtex4-2}

\usepackage{graphicx}
\usepackage{amsmath, amssymb}
\usepackage{multirow,bigdelim}
\usepackage{hyperref}
\usepackage{booktabs}
\usepackage{xcolor}
\definecolor{CMB_Thispaper}{HTML}{ff5f20}
\definecolor{CMB}{HTML}{2166ac}
\definecolor{BAO}{HTML}{000000}
\definecolor{BAO_thispaper}{HTML}{66c2a4}
\definecolor{Euclid}{HTML}{3f007d}
\definecolor{Euclid_thispaper}{HTML}{7fb3e0}
\hypersetup{
  colorlinks  = true,
  urlcolor    = blue,
  linkcolor   = blue,
  citecolor   = red
}
\usepackage[capitalize]{cleveref}

\newcommand{\orcid}[1]{\begingroup
  \hypersetup{hidelinks}\href{https://orcid.org/#1}{\includegraphics[width=10pt]{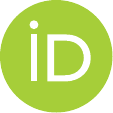}} \endgroup}

\newcommand{\mbkg}{\sum m_\nu^\mathrm{Backg.}}
\newcommand{\mpt}{ \sum m_\nu^\mathrm{Pert.}}
\newcommand{\dd}{\mathrm{d}} 
\newcommand{\aH}{\frac{a'}{a}} 
\newcommand{\Pcb}{P_{cb}} 
\newcommand{\dcb}{\delta_{cb}} 

\newcommand{\github}[1]{\href{https://github.com/#1}{\includegraphics[width=8pt]{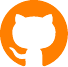}}}

\begin{document}

\title{Origin of cosmological neutrino mass bounds II: the power of matter}

\author{Toni Bertólez-Martínez\orcid{0000-0002-4586-6508}}
\email{bertolezmart@wisc.edu}
\affiliation{Department of Physics, Wisconsin IceCube Particle Astrophysics Center, \href{https://ror.org/01y2jtd41}{\color{black} University of Wisconsin, Madison}, Wisconsin 53706, USA}

\author{Ivan Esteban\orcid{0000-0001-5265-2404}}
\email{ivan.esteban@ehu.eus}
\affiliation{Department of Physics and EHU Quantum Center, \href{https://ror.org/000xsnr85}{\color{black}University of the Basque Country UPV/EHU}, PO Box 644, 48080 Bilbao, Spain}

\author{Rasmi Hajjar\orcid{0000-0002-9227-5364}}
\email{hajjar.44@osu.edu}
\affiliation{Center for Cosmology and AstroParticle Physics (CCAPP), \href{https://ror.org/00rs6vg23}{\color{black} Ohio State University}, Columbus, OH 43210}
\affiliation{Department of Physics, \href{https://ror.org/00rs6vg23}{\color{black} Ohio State University}, Columbus, OH 43210}
\affiliation{Department of Astronomy, \href{https://ror.org/00rs6vg23}{\color{black} Ohio State University}, Columbus, OH 43210}

\author{Olga Mena\orcid{0000-0001-5225-975X}}
\email{omena@ific.uv.es}
\affiliation{\href{https://ror.org/017xch102}{\color{black} Instituto de F\'{i}sica Corpuscular (IFIC)}, University of Valencia-CSIC, Parc Cient\'{i}fic UV, c/ Cate\-dr\'{a}tico Jos\'{e} Beltr\'{a}n 2, E-46980 Paterna, Spain}

\author{Jordi Salvado\orcid{0000-0002-7847-2142}}
\email{jsalvado@fqa.ub.edu}
\affiliation{Departament de Física Quàntica i Astrofísica and Institut de Ciències del Cosmos, \href{https://ror.org/021018s57}{\color{black} Universitat de Barcelona}, Diagonal 647, E-08028 Barcelona, Spain}

\date{\today}
\preprint{}

\begin{abstract}
Cosmological bounds on neutrino masses are approaching, or even contradicting, the lower limit from oscillations. Upcoming galaxy surveys should detect neutrino mass via the matter power spectrum, where neutrino free-streaming suppresses structure growth. In previous work, we separated neutrino-mass effects on the CMB into background ``energy-density'' effects, which modify the expansion rate; and perturbations ``neutrino-speed'' effects, which set the scale where neutrinos cluster. Here, we apply this separation to BAO and the matter power spectrum, determining which physical effects drive sensitivity and what a detection would measure. We find that CMB+BAO limits on perturbations effects are an order of magnitude weaker than on background effects. Importantly, we forecast that surveys such as Euclid can detect background effects at $\sim 3\sigma$, but may lack sensitivity to perturbations effects: the anticipated measurement would mainly probe the expansion history. Further work is needed to measure the neutrino free-streaming scale; we outline the requirements.~\github{ivan-esteban-phys/class_nu_bkg_pert}
\end{abstract}

\maketitle


\section{Introduction}
\label{sec:intro}

Neutrino oscillations have established that at least two neutrinos are massive, which is the first laboratory evidence of physics beyond the Standard Model. Oscillation experiments are sensitive to squared-mass differences, so they only provide a lower limit on the total neutrino mass, $\sum m_\nu\equiv m_1+m_2+m_3$: $\sum m_\nu\gtrsim0.06\,\mathrm{eV}$ for the normal mass ordering and $\gtrsim0.10\,\mathrm{eV}$ for the inverted ordering~\cite{deSalas:2020pgw,Esteban:2024eli,Capozzi:2021fjo}. Further laboratory searches have only yielded upper limits so far. The most constraining one comes from the KATRIN experiment, which measures the tritium $\beta$-decay spectrum near its endpoint and limits the effective electron-neutrino mass to $m_\beta<0.45\,\mathrm{eV}$~\cite{Katrin:2024cdt}, i.e., $\sum m_\nu\lesssim1.35\,\mathrm{eV}$. While laboratory experiments offer a direct and robust probe of the kinematic neutrino mass, their bounds are still an order of magnitude above the oscillation lower limits. A kinematic confirmation that neutrinos are massive, together with a measurement of the absolute neutrino mass scale, is lacking.

Cosmology offers a complementary probe, with a measurement anticipated soon~\cite{LSSTDarkEnergyScience:2012kar, Euclid:2024imf, DESI:2024hhd}. Relic neutrinos are nearly as abundant as CMB photons, so that even sub-eV masses leave a measurable imprint on cosmological observables~\cite{Lesgourgues:2013sjj}. After decoupling, relic neutrinos affect the rest of the Universe only gravitationally, through their energy and momentum. Their mass determines the redshift at which they become non-relativistic, affecting the evolution of the Universe in two distinct ways. First, their energy density dilutes as matter, which increases the matter content and changes the expansion history. Second, they move slower than light, they stop escaping from overdensities larger than their free-streaming scale, and they start clustering. The growth of structure then becomes scale-dependent, with a characteristic scale set by the neutrino mass~\cite{Doroshkevich:1980zs,1981SvA....25..521D,Hu:1997mj}. The first effect only sees the total energy density of cosmological neutrinos and how it dilutes, while the second is sensitive to how fast neutrinos move, which makes it closer to the kinematic mass probed in the laboratory.

Depending on the dataset, cosmological bounds range from $\sum m_\nu\lesssim0.3\,\mathrm{eV}$ down to $\lesssim0.05\,\mathrm{eV}$, already pressing against the lower limits from oscillations~\cite{Planck:2018vyg,DESI:2024mwx, DESI:2024hhd, Jiang:2024viw, Wang:2024hen, RoyChoudhury:2024wri,DESI:2025zgx, Elbers:2025vlz, AtacamaCosmologyTelescope:2025nti,SPT-3G:2025bzu,Chebat:2025kes}. However, cosmological inferences are indirect, and they rely on combining several datasets within an assumed cosmological model. Many of these datasets are not fully consistent within $\Lambda$CDM: DESI BAO and the CMB prefer different matter densities~\cite{DESI:2025zgx, DESI:2024mwx}, early- and late-Universe measurements prefer different $H_0$~\cite{Abdalla:2022yfr, DiValentino:2021izs, Verde:2019ivm, Verde:2023lmm, Hu:2023jqc, Schoneberg:2021qvd,Riess:2021jrx}, and some CMB observations show anomalous lensing~\cite{Planck:2018vyg, Motloch:2018pjy, Motloch:2019gux, Efstathiou:2019mdh, Rosenberg:2022sdy, Tristram:2023haj, Giare:2023aix,Cozzumbo:2025ewt}. The neutrino-mass bound is correlated with all of these quantities~\cite{RoyChoudhury:2018gay,DiValentino:2021imh, Naredo-Tuero:2024sgf, Allali:2024aiv, Loverde:2024nfi, diValentino:2022njd,Lynch:2025ine,Graham:2025dqn,Giare:2025ath,Green:2024xbb}, as well as with the equation of state of dark energy~\cite{Hannestad:2005gj, Vagnozzi:2018jhn, RoyChoudhury:2018vnm, Zhang:2015uhk, Zhang:2020mox, Wang:2016tsz, Yang:2017amu, Sharma:2022ifr, Zhao:2016ecj, DESI:2025fii, Elbers:2024sha,Qu:2026fkt,Ghedini:2025epp,Kibris:2026cqq,Yang:2026yaq} and with new physics in the neutrino sector~\cite{Chacko:2019nej, Chacko:2020hmh, Escudero:2020ped, FrancoAbellan:2021hdb, Farzan:2015pca, Oldengott:2019lke, Alvey:2021sji, Kreisch:2019yzn, Dvali:2016uhn, Lorenz:2018fzb, Escudero:2022gez, Sen:2024pgb, Benso:2024qrg, Craig:2024tky,Figueroa:2026jah}. Many of these degeneracies arise because, from the two neutrino-mass effects mentioned above, the impact on the expansion history is intrinsically rather degenerate with modified cosmological scenarios.

In previous work~\cite{Bertolez-Martinez:2024wez}, we separated these two effects by introducing two distinct phenomenological neutrino masses: $\mbkg$, which controls the evolution of the average neutrino energy density; and $\mpt$, which controls neutrino speeds and, therefore, the scale at which neutrinos cluster. Analyzing CMB data from Planck~\cite{Planck:2018vyg} within this separation, we found that CMB anisotropies mostly constrain $\mbkg$, while the bound on $\mpt$ is about three times weaker. 

In this work, we extend this separation to matter-clustering observables. Specifically, we study the impact of $\mbkg$ and $\mpt$ on BAO and on the full matter power spectrum. After updating the CMB bounds with the latest Planck, ACT and SPT data~\cite{Planck:2018vyg, AtacamaCosmologyTelescope:2025nti,SPT-3G:2025bzu}, we include DESI BAO measurements in our analysis~\cite{DESI:2025zgx}. In line with Ref.~\cite{Bertolez-Martinez:2024wez}, we find that current CMB and BAO data mainly constrain background neutrino-mass effects.

Most importantly, we forecast a possible observation of $\sum m_\nu$ by full-shape measurements of the matter power spectrum in galaxy surveys, whose sensitivity will be comparable to the lower limits from oscillations~\cite{LSSTDarkEnergyScience:2012kar, Euclid:2024imf, DESI:2024hhd}. Power-spectrum observables could give direct access to the neutrino free-streaming scale, whose determination should be less degenerate with anomalies or tensions in the background evolution. Choosing the Euclid survey as our benchmark, we find that \emph{ongoing galaxy surveys will also be mostly sensitive to background effects}. Determining the neutrino free-streaming scale, and with it a ``kinematic'' measurement of their mass, will remain a challenge. To facilitate further work, we make our modification of \texttt{CLASS} that separates background and perturbations neutrino-mass effects publicly available.~\github{ivan-esteban-phys/class_nu_bkg_pert}

The structure of the manuscript is as follows. In \cref{sec:formalism}, we review how we separate background and perturbations neutrino-mass effects. In \cref{sec:BAOs}, we study their impact on BAO, and in \cref{sec:pk}, on the matter power spectrum; focusing on the physical origin of different effects and how they could be disentangled. In \cref{sec:data}, we present our updated CMB bounds, combine them with DESI BAO measurements, and forecast the sensitivity of Euclid. We conclude in \cref{sec:conclusions}. In the Appendices, we provide further details on the effects on the power spectrum (\cref{app:power-spectrum}) and on our statistical analysis (\cref{sec:app_full_analysis}).

\section{Formalism}\label{sec:formalism}

We follow the framework introduced in our previous work~\cite{Bertolez-Martinez:2024wez}, to which we refer for technical details. In this Section, we summarize its logic, emphasizing the aspects relevant for the matter power spectrum, and clarify what the separation between ``background'' and ``perturbations'' implies.

After decoupling at very high redshift $z \sim 10^{10}$, neutrinos only affect cosmology through gravity, i.e., through their stress-energy tensor. Energy-momentum conservation fully fixes its evolution once three functions, a priori independent, are specified~\cite{Hu:1998kj,Bertolez-Martinez:2024wez},
\begin{equation}\label{eq:fsfunctions}
\renewcommand{\arraystretch}{1.3}
\setlength{\arraycolsep}{2pt}
\begin{array}{r@{\;}l@{\;}l@{}l}
\text{equation of state,}  & w_\nu(a)           & \rdelim\}{1}{2mm}[\;\text{homogeneous,}]     & \hphantom{\;\text{scale dependent}}\\[8pt]
\text{sound speed,}        & c^2_{\rm eff}(k,a) & \rdelim\}{2}{2mm}[\;\text{scale-dependent,}] & \\
\text{anisotropic stress,} & \sigma_\nu(k,a)        &                                             &
\end{array}
\end{equation}
with $a$ the scale factor and $k$ the comoving wavenumber. These three functions are determined by the microscopic physics, and, precisely because neutrinos interact only gravitationally with the rest of the Universe, \emph{they carry all the necessary information about the neutrino sector. The rest of the dynamics follows from conservation laws and the Einstein equations.} We stress that this description is exact: it is not a fluid approximation, and we assume no truncation of the Boltzmann hierarchy nor closure relation.

The equation of state $w_\nu\equiv p_\nu/\rho_\nu$ controls how fast the mean neutrino energy  density $\rho_\nu$ dilutes, with $p_\nu$ the neutrino pressure. This immediately follows from the covariant conservation of the neutrino stress-energy tensor at the background level, $\dd\log\rho_\nu/\dd\log a=-3(1+w_\nu)$. $\rho_\nu$ then affects the expansion rate of the Universe via the Friedmann equation, $(a'/a)^2 = 8 \pi Ga^2 \rho_\mathrm{tot}/3$. 

For standard massive neutrinos, $w_\nu$ evolves from $1/3$ to $0$ as they become non-relativistic, so that at late times neutrinos contribute to the matter budget as~\cite{SPT-3G:2025bzu, Mangano:2005cc}
\begin{equation}
\begin{split}
  \Omega_\nu h^2\simeq 10^{-3}\,\frac{\sum m_\nu}{0.1\,\mathrm{eV}}\,,&
  \\ f_\nu\equiv\frac{\Omega_\nu}{\Omega_m}\simeq 8 \times 10^{-3}\, \frac{\sum m_\nu}{0.1\,\mathrm{eV}}\,,&
\end{split}
  \label{eq:fnu}
\end{equation}
with $\Omega_i$ the present density parameter of the species $i$, $h\equiv H_0/(100\,{\rm km\,s^{-1}\,Mpc^{-1}})$ the reduced Hubble constant, $\Omega_m \equiv \Omega_\mathrm{cdm} + \Omega_\mathrm{baryon} + \Omega_\nu$, and $f_\nu$ the fraction of non-relativistic matter in neutrinos.  The equation of state is a collective property of cosmological neutrinos, and can be modified by new physics even if laboratory neutrino masses remain unchanged~\cite{Esteban:2022rjk}. Its impact is also, in general, rather degenerate with other cosmological parameters that modify the overall background expansion history of the Universe~\cite{Bertolez-Martinez:2024wez}.

This is what we refer to as ``background'' effects of neutrino masses: the transition in the equation of state and the corresponding neutrino contribution to the energy budget of the Universe. In short, the higher the neutrino mass, the larger the neutrino energy density, and the faster the Universe expands. As we describe below, we capture these effects in the parameter $\mbkg$.

Inhomogeneities in the neutrino energy-momentum distribution, namely the density contrast $\delta_\nu\equiv\delta\rho_\nu/\rho_\nu$ and the velocity divergence $\theta_\nu$, evolve as dictated by the covariant conservation of the neutrino stress-energy tensor. In the comoving synchronous gauge,~\cite{Ma:1995ey,Hu:1998kj,Bertolez-Martinez:2024wez} \par
\begin{align}
  \begin{split}
  \delta_\nu' &= -(1+w_\nu)\left(\theta_\nu+\frac{h'}{2}\right)
             -3\aH\left(c^2_{\rm eff}-w_\nu\right)\delta_\nu \\
          &\quad -9\left(\aH\right)^2(1+w_\nu)\left(c^2_{\rm eff}-c^2_{\rm ad}\right)\frac{\theta_\nu}{k^2}\,,
  \end{split}
  \label{eq:delta}\\
  \theta_\nu' &= -\aH\left(1-3c^2_{\rm eff}\right)\theta_\nu
             +\frac{c^2_{\rm eff}}{1+w_\nu}\,k^2\delta_\nu
             -k^2\sigma_\nu\, .
  \label{eq:theta}
\end{align}
Primes denote derivatives with respect to conformal time $\tau$, $\aH = aH$ is the conformal Hubble rate, $h$ is the trace of the metric perturbation in the synchronous gauge, and $c^2_{\rm ad}\equiv w_\nu-w_\nu'/[3\aH(1+w_\nu)]$ is the adiabatic sound speed, fixed by the background evolution~\cite{Hu:1998kj}. Physically, neutrinos fall into potential wells, $h$; while their rest-frame isotropic and anisotropic momentum flows, $c^2_{\rm eff}$ and $\sigma_\nu$ respectively, resist the infall because individual neutrinos stream out of overdensities. (If neutrinos were a fluid in equilibrium, $c^2_\mathrm{eff}$ and $\sigma_\nu$ would correspond to sound speed---pressure per unit energy density---and anisotropic stress, respectively; hence their naming.) $\delta_\nu$ and $\theta_\nu$ then modify the evolution of the Universe through the perturbed Einstein equations.

The competition between gravity and neutrino streaming is scale-dependent. In the standard scenario, this scale dependence is captured by and defines the free-streaming scale~\cite{Shoji:2010hm, Lesgourgues:2013sjj},
\begin{equation}
\label{eq:k_FS}
    k_{\rm FS}(a)\equiv\sqrt{\frac{3}{2}}\,\frac{a'/a}{c_\nu}\, ,
\end{equation}
with $c_\nu \equiv \langle q/\epsilon\rangle$ the average neutrino speed as measured by comoving observers, $q$ comoving momentum, $\epsilon\equiv\sqrt{q^2+a^2m_\nu^2}$, and $m_\nu\equiv\sum m_\nu/3$ (we assume three degenerate neutrinos). Physically, $k_\mathrm{FS}$ is inversely proportional to the comoving distance traveled by neutrinos in a Hubble time. For $k\ll k_{\rm FS}$ neutrinos cluster like CDM, whereas for $k\gg k_{\rm FS}$ they free-stream out of potential wells. At the microscopic level, $1/k_{\rm FS}$ is smaller than the horizon because neutrinos, once non-relativistic, move slower than light. In this sense, the free-streaming scale is closer to the notion of the kinematic mass of a particle than the purely background effect driven by the change in the equation of state.

These effects are what we refer to as ``perturbations'' effects of neutrino masses. In short, the higher the neutrino mass, the smaller the scale at which neutrino perturbations cluster, which leaks to other perturbations via gravity. As we describe below, we capture these effects in the parameter $\mpt$. 

As a final remark and summary, \emph{the only building blocks of our formalism are energy conservation at the background and perturbations level, plus consistency between background and perturbations when $k \to 0$}. The consistency requirement enters when we write the equations in terms of the gauge-invariant variable $c^2_{\rm eff}$. This guarantees that, for adiabatic initial conditions, super-horizon modes evolve at $k\tau\to 0$ as a locally time-shifted background for \emph{any} choice of $c^2_{\rm eff}$ and $\sigma_\nu$~\cite{Bardeen:1980kt, Kodama:1984ziu,Weinberg:2003sw, Bertolez-Martinez:2024wez}. Other parametrizations of the perturbations equations \cref{eq:delta,eq:theta} would not make it consistent to specify the evolution of perturbations independently of $w_\nu$, and such a specification may not even be gauge-invariant~\cite{Bertolez-Martinez:2024wez}.

The aim of the separation we introduce is to quantify the independent impact of neutrino energy density and free-streaming regardless of the observable. As such, perturbations effects and observables, such as power spectra, are not independent of the background. For instance, neutrino perturbations gravitate through $\delta\rho_\nu=\rho_\nu\delta_\nu$, i.e., weighted by the neutrino energy density $\rho_\nu$ that is a background quantity. This is different from, e.g., Refs.~\cite{Loverde:2024nfi, Elbers:2025vlz, Lynch:2025ine, Craig:2024tky, Green:2024xbb, Cozzumbo:2025ewt, Graham:2025dqn, Ge:2026ndl}, that split $\sum m_\nu$ by the observable it affects.

In the standard scenario, all three functions in \cref{eq:fsfunctions} are fixed by a single parameter, $\sum m_\nu$. However, the physics behind ``background'' and ``perturbations'' dynamics is very different, so we separate them phenomenologically. Following Ref.~\cite{Bertolez-Martinez:2024wez}, we compute $w_\nu$ for non-interacting neutrinos of total mass $\mbkg$, and $\{c^2_{\rm eff},\sigma_\nu\}$ from the Boltzmann equation for non-interacting neutrinos of total mass $\mpt$~\cite{Ma:1995ey,Lesgourgues:2011rh}. $\mbkg$ sets the energy stored in neutrino masses and how it dilutes, including $f_\nu$ in \cref{eq:fnu}; while $\mpt$ sets the neutrino speeds, and thus $k_{\rm FS}$ in \cref{eq:k_FS}. The standard scenario is recovered for $\mbkg=\mpt$.

\section{Impact on BAO}\label{sec:BAOs}

We start discussing the separate background and perturbations effects of neutrino masses on matter-clustering observables with Baryon Acoustic Oscillations (BAO). They are particularly interesting because, on the one hand, their extraction is particularly clean; and on the other hand, their determination by DESI~\cite{DESI:2024mwx, DESI:2025zgx} provides one of the strongest current limits on neutrino masses.

BAO measurements trace the physics behind the sound waves in the early Universe by detecting a standard-ruler feature in the late-time distribution of galaxies and other possible tracers.
The size of the acoustic scale is about 150 Mpc, which is large enough to avoid large contributions from nonlinearities at late times. A very large volume is needed to detect the BAO signature, making three-dimensional maps from large-scale galaxy surveys crucial for its measurement. The BAO feature is defined as a peak of clustering at the scale $r_d$, the sound horizon at the baryon drag epoch. In terms of cosmological parameters, within $\Lambda$CDM $r_d$ is approximately given by~\cite{BOSS:2014hhw}
\begin{equation}
\begin{split}
\label{eq:rd_neutrino_masses}
r_d \simeq&\  146.8\, {\rm Mpc}
\left(\frac{\Omega_b h^2}{0.0224}\right)^{-0.128}
\left(\frac{\Omega_{cb} h^2}{0.1432}\right)^{-0.254}\times \\ &\times 
\exp \left[-72.3(\Omega_\nu h^2 + 0.0006)^2\right]\,,
\end{split}
\end{equation}
where $\Omega_c \equiv \Omega_\mathrm{cdm}$, $\Omega_b \equiv \Omega_{\rm baryon}$, $\Omega_{cb} \equiv \Omega_c + \Omega_b$, and the number of effective relativistic degrees of freedom is assumed to be $N_{\rm eff}=3.044$. 

\begin{figure*}[t]
    \centering
    \includegraphics[width=1\linewidth]{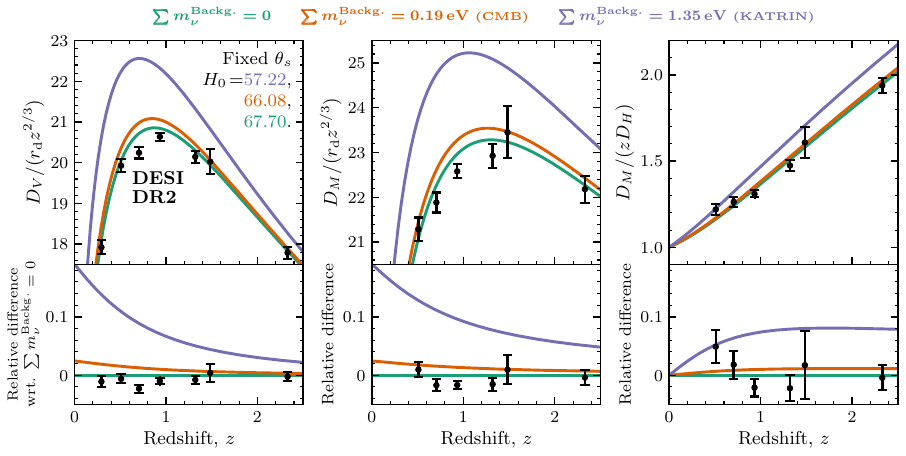}
    \caption{Impact of $\mbkg$ on Baryon Acoustic Oscillations at fixed $\Omega_bh^2$, $\Omega_ch^2$ and $\theta_s$, compared with DESI DR2 data. \emph{Once $\theta_s$ is fixed by the CMB, increasing $\mbkg$ reduces $H_0$. This increases all low-redshift distances, with DESI data being closest to the massless-neutrino scenario.}}
    \label{fig:BAOs}
\end{figure*}

Measuring this acoustic scale along the line of sight at different redshifts determines the expansion rate $H(z)$, or, equivalently, its associated distance $D_H(z)$,
\begin{equation}\label{eq:Hubble-BAO}
D_H(z)=\frac{1}{H(z)}\, .
\end{equation}
Measuring the same acoustic scale across the line of sight determines the transverse comoving
distance, which, assuming a flat Universe, reads
\begin{equation}\label{eq:transverse-BAO}
D_M(z)=\frac{1}{H_0}\int_0^z\frac{\dd z'}{H(z')/H_0}\, .
\end{equation}
The isotropic (or spherically-averaged) BAO distance $D_V(z)\equiv [zD_M(z)^2D_H(z)]^{1/3}$ is a frequently-used combination of the line-of-sight and the transverse distance scales. Since all these three distances are measured relative to the sound horizon, the directly constrained quantities are the ratios $D_M/r_d$, $D_H/r_d$ and $D_V/r_d$. In terms of neutrino-mass effects, as \cref{eq:rd_neutrino_masses,eq:Hubble-BAO,eq:transverse-BAO} show, \emph{BAO distances are a purely background observable, sensitive to $\mbkg$ but not to $\mpt$}.

Moreover, BAO distances alone cannot distinguish neutrinos with sub-eV masses from CDM. Before recombination, sub-eV neutrinos are relativistic, and the sound horizon depends on $\Omega_{cb}h^2$ and $\Omega_bh^2$ but only negligibly on $\mbkg$, see \cref{eq:rd_neutrino_masses}. And, at the redshifts probed by galaxy surveys, neutrinos have already become non-relativistic and contribute to the expansion rate exactly as CDM. Neutrino masses are only probed when BAO are combined with CMB data. This fixes, on the one hand, $\Omega_{cb}h^2$ and $\Omega_bh^2$ through the relative heights of the acoustic peaks. On the other hand, it sets a degenerate relationship between $\mbkg$ and $H_0$, by determining the angular size of the sound horizon at recombination $\theta_s$~\cite{Lesgourgues:2013sjj,Archidiacono:2016lnv,Loverde:2024nfi,Lynch:2025ine,Bertolez-Martinez:2024wez}: neutrino masses increase the expansion rate and reduce the comoving distance to last scattering. To keep $\theta_s$ fixed, this must be compensated by a smaller dark-energy density, i.e., by a lower $H_0$.

\Cref{fig:BAOs} shows how, after including CMB information, $\mbkg$ affects BAO data. We show its effect on the isotropic and transverse BAO distances relative to the sound horizon, and on the ratio of the transverse to longitudinal BAO distances; compared with DESI DR2 measurements~\cite{DESI:2025zgx}. We fix $\Omega_bh^2$, $\Omega_ch^2$ and $\theta_s$, which are precisely measured by the CMB, and we show the neutrino-mass impact for $\mbkg=0.19\,$eV (current CMB bound~\cite{SPT-3G:2025bzu}) and $1.35\,$eV (current KATRIN~\cite{Katrin:2024cdt} bound). 

For these neutrino masses, their effect on $r_d$ is below the percent level as mentioned above, see also \cref{eq:rd_neutrino_masses}. The larger impact in \cref{fig:BAOs} is due to the CMB-driven degeneracy between $\mbkg$ and $H_0$ discussed above. For the neutrino masses shown in the Figure, to keep $\theta_s$ fixed, $H_0$ must be decreased from $67.7$ down to $66.1$ or $57.2$~km\,s$^{-1}$\,Mpc$^{-1}$ (see the figure). At the low redshifts probed by DESI, where dark energy is relevant, the lowered $H_0$ (and the larger $\Omega_m$, since we fix $\Omega_b h^2$ and $\Omega_c h^2$) increases BAO distances. From \cref{fig:BAOs}, both $\mbkg=1.35\,$eV and the CMB bound $\mbkg=0.19\,$eV are clearly disfavored once DESI data are included.

\begin{figure}
    \centering
    \includegraphics[width=\linewidth]{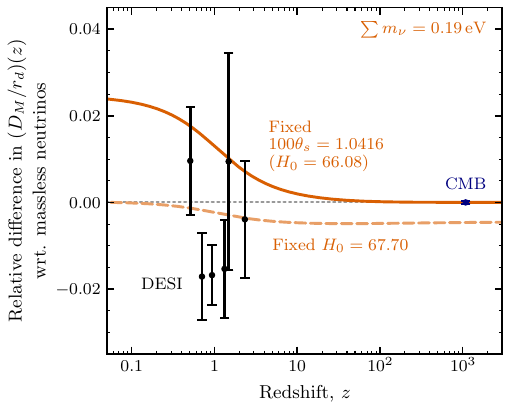}
    \caption{Intertwined impact of $\mbkg$ on BAO and CMB measurements of the acoustic scale. Neutrino masses increase the expansion rate of the Universe, distorting the high-redshift CMB observable (dashed). To match data, this must be compensated by a reduced $H_0$ (solid), which affects low-redshift BAO observables. \emph{Tight BAO limits on neutrino masses fully stem from degeneracies within $\Lambda$CDM.}}
    \label{fig:BAO-degeneracy}
\end{figure}

\Cref{fig:BAO-degeneracy} isolates the mechanism through which BAO data are sensitive to $\mbkg$, for the specific case of $D_M/r_d$ (for other distances, the result is similar). At fixed $H_0$ (dashed), $\mbkg$ only changes low-redshift distances at the $\lesssim 0.5\%$ level, well below DESI uncertainties. However, it does shift the distance to last scattering, which the CMB strongly disfavors (point at the rightmost edge of the figure). Once $H_0$ is lowered to keep $\theta_s$ fixed (solid), the CMB is matched, but low-redshift distances increase by $\lesssim2\%$. DESI data exclude this increase. In conclusion, the sensitivity of BAO data to $\mbkg$ does not come from a distinctive neutrino signature at low redshift, but from the $H_0$ shift required by the CMB, i.e., from parameter degeneracies within $\Lambda$CDM. Any other modification of the background evolution that alters this degeneracy, such as dynamical dark energy, also alters the inferred $\mbkg$~\cite{Hannestad:2005gj, Vagnozzi:2018jhn, RoyChoudhury:2018vnm, Zhang:2015uhk, Zhang:2020mox, Wang:2016tsz, Yang:2017amu, Sharma:2022ifr, Zhao:2016ecj, DESI:2025fii, Elbers:2024sha,Qu:2026fkt,Ghedini:2025epp,Kibris:2026cqq,Yang:2026yaq}.

\section{Impact on the power spectrum}\label{sec:pk}
As discussed above, BAO distances are purely background quantities. They only constrain neutrino background effects, and they do so through degeneracies within $\Lambda$CDM. The full matter power spectrum measured by, e.g., galaxy surveys~\cite{LSSTDarkEnergyScience:2012kar, Euclid:2024imf, DESI:2024hhd}, is sensitive to both background and perturbations effects. In this Section, we discuss the physical neutrino-mass effects on the matter power spectrum, separating background from perturbations. We study their origin and what is required to distinguish them observationally, with a focus on perturbations effects that, as argued above, are more direct tracers of neutrinos not moving at the speed of light.

\begin{figure}
    \centering
    \includegraphics[width=1\linewidth]{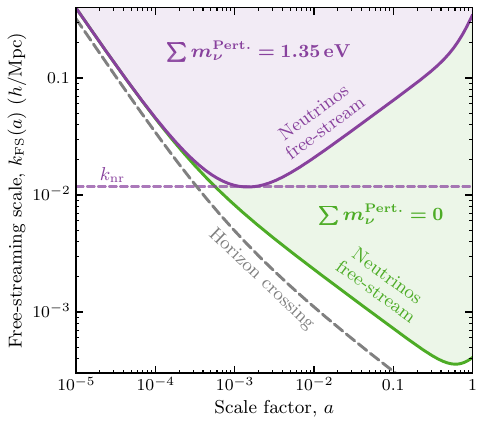}
    \caption{Neutrino free-streaming scale for different $\sum m_\nu^\mathrm{Pert.}$ (see text for details). Its minimum, $k_\mathrm{nr}$, sets the scale at which neutrino perturbations cluster. \emph{Measuring neutrino perturbations clustering demands sensitivity at $k \lesssim 10^{-2}\,h/\mathrm{Mpc}$.}}
    \label{fig:free-streaming}
\end{figure}

\Cref{fig:free-streaming} shows the neutrino free-streaming scale $k_{\rm FS}$, defined in \cref{eq:k_FS} above, whose behavior allows one to understand perturbations neutrino-mass effects on the power spectrum. As discussed above, $k_\mathrm{FS}$ is inversely proportional to the comoving distance traveled by neutrinos in a Hubble time. If $k \ll k_\mathrm{FS}$, neutrino perturbations cluster. Physically, the mode is so large that neutrinos do not escape from it within the age of the Universe. If $k \gg k_\mathrm{FS}$, neutrino perturbations free-stream. Physically, the mode is so small that all neutrinos escape from it. 

As \cref{fig:free-streaming} shows, $k_\mathrm{FS}$, and a mode being smaller or larger than it, depends on time. When neutrinos are relativistic and move at the speed of light, $k_\mathrm{FS}$ is of the order of the inverse comoving horizon. It therefore gets reduced as the Universe expands. Physically, as the age of the Universe increases, neutrinos travel a longer distance in a Hubble time. When neutrinos become non-relativistic, their speed gets reduced, and $k_\mathrm{FS}$ increases as shown in \cref{fig:free-streaming}. Physically, the distance they can travel in a Hubble time gets reduced.

The minimum value of $k_\mathrm{FS}$, $k_\mathrm{nr}$, is attained around the time when neutrinos become non-relativistic. It is the physical scale that separates modes that satisfy $k \ll k_\mathrm{FS}$ all their time inside the horizon from modes that satisfy $k \gg k_\mathrm{FS}$ most of their time inside the horizon. In other words, $k_\mathrm{nr}$ separates modes where neutrino perturbations have always clustered ($k \ll k_\mathrm{nr}$) from modes where neutrino perturbations have mainly free-streamed ($k \gg k_\mathrm{nr}$). Numerically,~\cite{Lesgourgues:2013sjj}
\begin{equation} \label{eq:knr_approx}
    k_\mathrm{nr} \simeq 10^{-2}\,h/\mathrm{Mpc}\,\sqrt{\frac{\mpt}{\mathrm{eV}}}\, .
\end{equation}

In the following, we describe neutrino-mass effects on the power spectrum by comparing the different Fourier wavenumbers $k$ to $k_{\rm nr}$. In \Cref{app:power-spectrum}, we provide full analytical derivations for most of the effects, and figures that further illustrate and confirm our results.

\begin{figure}
    \centering
    \includegraphics[width=1\linewidth]{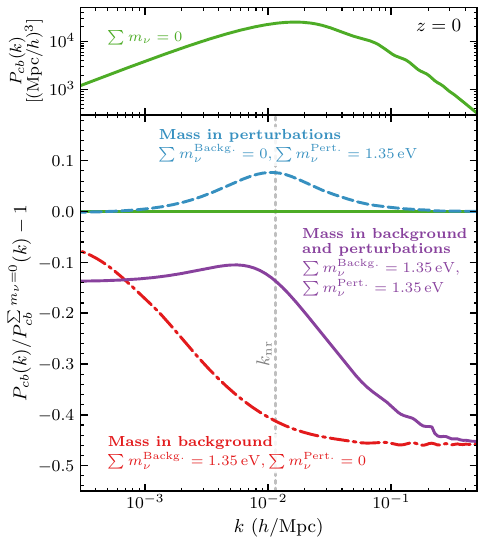}
    \caption{Background- and perturbations-induced impact of $\sum m_\nu$ on the power spectrum. As detailed in the main text, at large $k$ the enhanced background expansion rate suppresses structure formation, and at small $k$ this is compensated by neutrino perturbations clustering. \emph{Detecting the transition, controlled by $k_\mathrm{nr}$, is a smoking gun of perturbations-induced effects, i.e., a ``kinematic'' measurement of the neutrino mass.}}
    \label{fig:power-spectrum}
\end{figure}

\Cref{fig:power-spectrum} shows how $\mbkg$ and $\mpt$ leave distinct signatures in the power spectrum. We show the CDM+baryon power spectrum, $\Pcb$, since this is what galaxy power spectra trace~\cite{Ichiki:2011ue, Villaescusa-Navarro:2013pva, Castorina:2013wga, Costanzi:2013bha, Raccanelli:2017kht, Vagnozzi:2018pwo}. We compare the zero-redshift power spectrum between a massless-neutrino scenario, and scenarios with massive neutrinos in the standard case (purple), with only background-mass effects (red), or with only perturbations-mass effects (blue). We also show for reference the value of $k_\mathrm{nr}$ corresponding to that neutrino mass. To better represent the effect of neutrino masses, in the figure we fix the $\Lambda$CDM parameters $\{H_0,\, \Omega_b h^2,\, \Omega_{c}h^2,\, A_s,\,n_s,\,\tau_{\rm reio}\}$ to the posterior means of the CMB SPT+Planck18+ACT (SPA) data combination~\cite{SPT-3G:2025bzu}. Within this setup, increasing $\mbkg$ increases $\Omega_m$ and decreases $\Omega_\Lambda$. 

To get physical insight on the different neutrino-mass effects, we follow the growth equation for the CDM+baryon density contrast~\cite{Lesgourgues:2013sjj}, whose square is $\Pcb$,
\begin{equation}\label{eq:deltacb-tot}
    \dcb''+\aH\dcb'=\frac{3}{2}\left(\aH\right)^2\left(\delta_{\rm tot}+3\frac{\delta p_{\rm tot}}{\rho_{\rm tot}}\right)\, .
\end{equation}
Here, $\delta_{cb} \equiv \frac{\delta_c \rho_c + \delta_b \rho_b}{\rho_c + \rho_b}$, with $\delta_c$, $\rho_c$, $\delta_b$, and $\rho_b$ are the CDM and baryon density contrasts and background densities, respectively; and $\delta_{\rm tot}$ and $\delta p_{\rm tot}$ the total density contrast and pressure perturbation of the Universe, respectively. The second term in the left-hand side of \cref{eq:deltacb-tot} corresponds to Hubble drag, while the right-hand side is the gravitational pull responsible for structure growth. 

We begin with the well-known effect of neutrino free-streaming suppressing the growth of small-scale modes, $k\gg k_{\rm nr}$. At these scales, neutrinos have free-streamed for most of the time spent inside the horizon (see \cref{fig:free-streaming}). Velocity dispersions prevent neutrino clustering, and neutrino perturbations are thus suppressed as $\delta_\nu\sim (k_{\rm FS}/k)^2\dcb$~\cite{Ringwald:2004np}. At low redshifts, they have decayed completely and $\delta p_{\rm tot}$ and $\delta_\nu$ are negligible in \cref{eq:deltacb-tot}. However, massive neutrinos increase the total energy density of the Universe, increasing the Hubble drag. In other words, in \cref{eq:deltacb-tot} there is, for the same Hubble drag, less gravitational pull. As a consequence, the growing-mode solution to \cref{eq:deltacb-tot}
\begin{equation}
    \dcb\propto a^{1-3f_\nu/5}\, ,
\end{equation}
grows slower than in the massless-neutrino scenario, $\dcb \propto a$~\cite{Lesgourgues:2013sjj,Bond:1980ha, Hu:1997vi, Hu:1997mj}.

As we derive in \cref{app:power-spectrum} (see also Refs.~\cite{Hu:1997mj, Hu:1997vi, Eisenstein:1997jh, Lesgourgues:2013sjj}), this reduced growth suppresses the present-day power spectrum with respect to the massless-neutrino scenario by a factor
\begin{equation}\label{eq:small-scale-suppression}
        \frac{\Pcb^{\sum m_\nu \neq 0}}{\Pcb^{\sum m_\nu = 0}}(k\gg k_{\rm nr})\approx(1-5f_\nu)\, ,
\end{equation}
where the approximation holds best for $\sum m_\nu\gtrsim 0.3\, \rm eV$. 

The suppression is caused solely by a Hubble expansion rate that is faster than that of a massless-neutrino Universe. \emph{It is therefore a background effect of the neutrino mass}. In other words, the existence of a suppression at $k\to\infty$ is a consequence of the existence of \emph{a} free-streaming scale, no matter its value (for $\mpt = 0$, this scale is essentially the Hubble horizon). The perturbations mass $\mpt$ only determines the scale at which suppression begins, namely $k_{\rm nr}$; but the \emph{size} of the suppression is entirely controlled by the background through $f_\nu$. This can be seen in \cref{fig:power-spectrum}: the two curves with $\mbkg = 1.35\, \rm eV$ (purple and red) reach the same suppression at $k\gg k_{\rm nr}$ despite having different values of $\mpt$.

The perturbations mass $\mpt$ can only be determined at $k\sim k_{\rm nr}$, where neutrino clustering enhances the power spectrum as shown in \cref{fig:power-spectrum} (see Ref.~\cite{Hu:1997vi} for additional analytic insight).

We finish with the impact on large scales $k \ll k_\mathrm{nr}$. In the standard scenario where $\mbkg = \mpt$, these scales enter the horizon after neutrinos become non-relativistic, so they always cluster like CDM (see \cref{fig:free-streaming}). Neutrinos then follow the same equations of motion as CDM, and $\delta_\nu = \dcb$, $\delta p_{\rm tot} = 0$. \Cref{eq:deltacb-tot} is then the same as for massless neutrinos, where both $\delta_\nu$ and $\rho_\nu$ have redshifted away at late times (see \cref{app:power-spectrum} for details). Physically, massive neutrinos increase both the Hubble drag and gravitational pull, and the net effect on matter perturbation growth cancels. During matter domination, the power spectrum is then identical among massless and massive neutrinos when evaluated at the same conformal time. The effect of neutrino masses comes only due to the increased $\Omega_m$, as non-relativistic neutrinos contribute to the matter energy density at late times, and it is twofold. On the one hand, the increase in $\Omega_m$ reduces the conformal age of the Universe, which suppresses the power spectrum by a factor $(1-f_\nu)^2$ (see \cref{app:power-spectrum}). In other words, for increased matter density and fixed $H_0$ the Universe is younger, so perturbations have less time to grow. On the other hand, the increase in $\Omega_m$ reduces $\Omega_\Lambda$, and the cosmological constant suppresses less the late-time growth of structure. Overall, the power spectrum gets suppressed with respect to the massless neutrino scenario by a factor $\simeq 1-1.54 f_\nu$ (see \cref{app:power-spectrum} for details). \Cref{fig:power-spectrum} shows this suppression as the $k\to0$ asymptote of the purple curve.

In the scenario where $\mbkg = 0$ but $\mpt > 0$, by the time large-scale perturbations enter the horizon the neutrino energy density has decayed, so that the impact of neutrino perturbations is negligible. \Cref{fig:power-spectrum} shows this as the $k\to0$ asymptote of the blue curve.

Finally, in the scenario where $\mbkg>0$ but $\mpt=0$, neutrinos do not cluster as CDM; instead, they have large velocity dispersions (macroscopically, pressure). As we derive in \cref{app:power-spectrum}, the total gravitational pull of neutrinos stays the same as in the standard scenario above, i.e.,
\begin{equation}\label{eq:pressure-compensation}
    \delta_\nu+3\frac{\delta p_\nu}{\rho_\nu}=\dcb\, ,
\end{equation}
so that the neutrino density contrast $\delta_\nu$ gets reduced but \cref{eq:deltacb-tot} stays unchanged. However, the Einstein equations relate the total density contrast to the conserved super-horizon comoving curvature perturbation $\mathcal{R}$. Since the latter is fixed by inflation, a smaller density contrast in the neutrino sector implies a larger density contrast in the CDM+baryon sector, which enhances $\Pcb$. As we derive in \cref{app:power-spectrum}, this enhancement is given by  $\simeq 1+0.99 f_\nu$. To this, one must add the $1-1.54f_\nu$ suppression due to the modified $\Omega_m$ discussed above. \Cref{fig:power-spectrum} shows the final result as the difference in the $k \to 0$ asymptotes of the red and purple curves. This enhancement seems to be, paradoxically, an effect of perturbations quantities at super-horizon scales. As mentioned in \cref{sec:formalism}, when $k\rightarrow0$, perturbations quantities become irrelevant for adiabatic perturbations, so the red and purple curves should have the same asymptote. Actually, a difference is only visible because we plot the \emph{ratio} between power spectra for different $\mpt$. If we were to plot the power spectra themselves, we would see that $\Pcb \rightarrow 0$ as $k \rightarrow 0$ irrespective of $\mpt$, so that the $k \to 0$ limit is indeed independent of $\mpt$.

In summary, the full-shape power spectrum is sensitive to both background and perturbations neutrino-mass effects. The former are stronger and suppress growth due to the increased expansion rate of the Universe, while the latter enhance growth due to neutrinos clustering above the free-streaming scale. Detecting $\mpt$ via power-spectrum measurements requires sensitivity around $k_\mathrm{nr}$, which from \cref{eq:knr_approx} is a relatively large scale. In the section below, we quantify the sensitivity of upcoming data to these effects.

\section{Data analysis and results}\label{sec:data}

In the Sections above, we have discussed how our phenomenological split between background and perturbations neutrino masses, $\sum m_\nu^\mathrm{Backg.}$ and $\sum m_\nu^\mathrm{Pert.}$, affects two important matter-clustering observables: BAO and the full linear matter power spectrum. In this Section, we confront this with data. We quantify current and projected constraints on $\sum m_\nu^\mathrm{Backg.}$ and $\sum m_\nu^\mathrm{Pert.}$ by carrying out an analysis of DESI BAO data and a forecast of the Euclid survey, both combined with the most recent CMB data. To do so, we modify the public code \texttt{CLASS}~\cite{Lesgourgues:2011re, Blas:2011rf, Lesgourgues:2011rg, Lesgourgues:2011rh}, and we explore the parameter space with the public Markov Chain Monte Carlo code \texttt{COBAYA}~\cite{Torrado:2020dgo, 2019ascl.soft10019T}. In \cref{sec:app_full_analysis}, we summarize our priors and convergence criteria, and we provide the full results of our analysis. To facilitate future work, we make our modification of \texttt{CLASS} publicly available.~\github{ivan-esteban-phys/class_nu_bkg_pert}

\subsection{Updated CMB constraints}\label{sec:CMBresults}

First, we update our previous analysis of CMB data in Ref.~\cite{Bertolez-Martinez:2024wez} by combining measurements of Planck 2018~\cite{Planck:2018vyg} with the latest data from ACT~\cite{AtacamaCosmologyTelescope:2025blo} and SPT~\cite{SPT-3G:2025bzu} temperature, polarization, and lensing power spectra (\texttt{TT, TE, EE+lowE+lensing}). We apply the same procedure and multipole cuts as in Ref.~\cite{SPT-3G:2025bzu}. We refer to this combination as CMB SPA, or SPA for short.

\begin{figure*}
    \centering
    \includegraphics[width=0.492\textwidth]{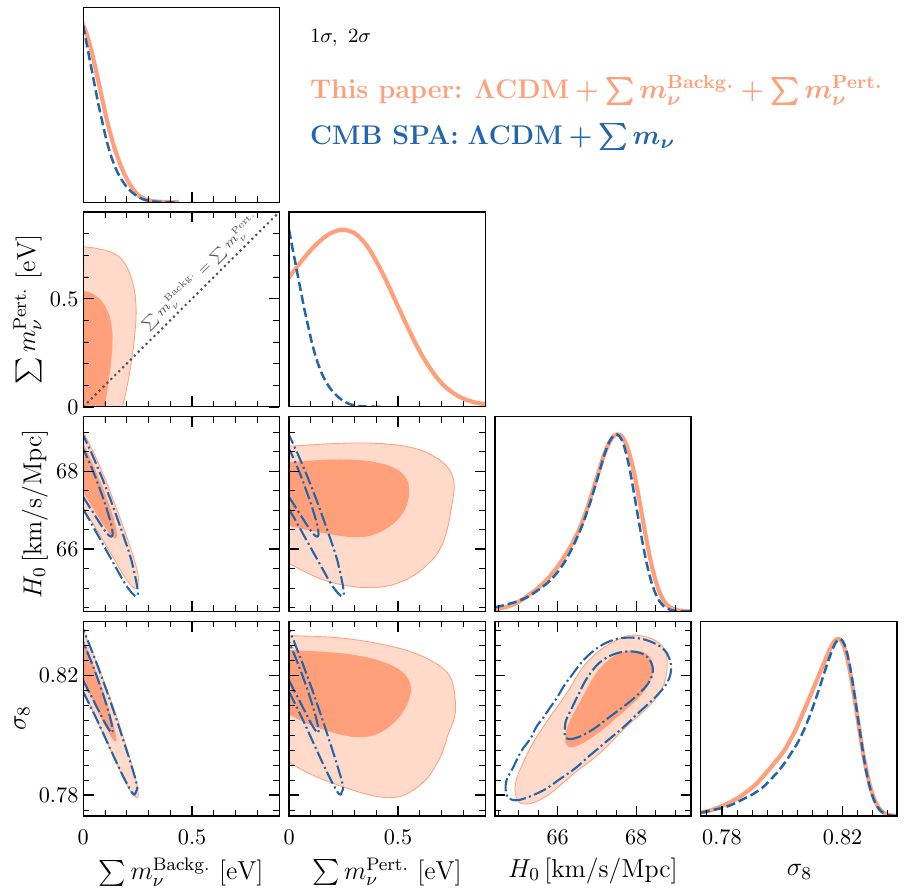}
    \hfill
    \includegraphics[width=0.492\textwidth]{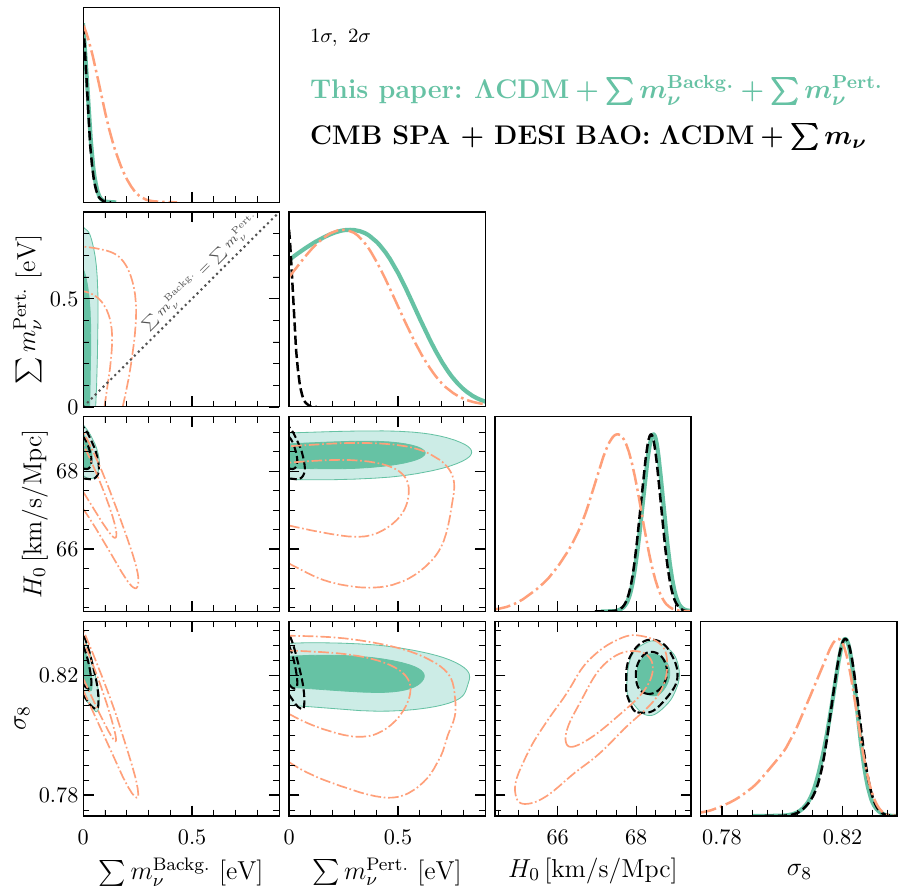}
    \caption{Limits on background and perturbations neutrino-mass effects from the latest CMB [left] and CMB+BAO [right] data. From CMB data, the limit on $\sum m_\nu^\mathrm{Pert.}$ gets strongly relaxed with respect to $\sum m_\nu^\mathrm{Backg.}$; BAO data only limit $\sum m_\nu^\mathrm{Backg.}$. \emph{While current cosmology data place very tight constraints on neutrino masses, perturbations effects remain relatively unconstrained.}}
    \label{fig:SPA_and_DESI_triangle}
\end{figure*}

\Cref{fig:SPA_and_DESI_triangle} (left panel) shows that current CMB data, while more stringent than the Planck 2018 analysis in Ref.~\cite{Bertolez-Martinez:2024wez}, still mainly constrain background neutrino-mass effects. As in Ref.~\cite{Bertolez-Martinez:2024wez}, our limit on $\sum m_\nu^\mathrm{Pert.}$ is a factor of $\sim 3$ weaker than that on $\sum m_\nu^\mathrm{Backg.}$, which in turn is comparable to the limit in the standard scenario. Numerically, we find the following 95\% CL limits
\begin{align}
    & \sum m_\nu< 0.19~\mathrm{eV} \qquad & \text{({\color{CMB}Planck+ACT+SPT}~\cite{SPT-3G:2025bzu})} \, , \nonumber \\
    & \sum m_\nu^\mathrm{Backg.} < 0.20~\mathrm{eV} \qquad& \text{({\color{CMB_Thispaper}CMB SPA, this paper})}\,, \nonumber \\
    & \sum m_\nu^\mathrm{Pert.} < 0.63~\mathrm{eV} \qquad& \text{({\color{CMB_Thispaper}CMB SPA, this paper})}\,. \nonumber 
\end{align}
Compared to Ref.~\cite{Bertolez-Martinez:2024wez}, with new CMB data the limits improve by $\sim 20\%$--$30\%$. As we discuss in \cref{sec:app_full_analysis}, there is a small preference for $\mpt \neq 0$ driven by the CMB lensing anomaly. This is our baseline CMB data that we combine with matter clustering observables.

\subsection{DESI BAO}\label{sec:BAO_result}

As discussed above, BAO data are only sensitive to background neutrino-mass effects. Therefore, we expect DESI data to tighten the CMB limit on $\mbkg$ at a level comparable to the standard scenario.

\Cref{fig:SPA_and_DESI_triangle} (right panel) illustrates that the tight DESI BAO constraint on $\sum m_\nu$ can be translated to a tight constraint on $\mbkg$. To the CMB data described above, we add BAO data from DESI DR2~\cite{DESI:2025zgx}, and for reference we also show the CMB-only constraints. As in the standard scenario, there is a slight tension in $H_0$ that can be linked to the tight neutrino-mass limit (see \cref{fig:BAOs,fig:BAO-degeneracy} and the discussion in \cref{sec:BAOs}).  

The $95\%$ CL limits on the total neutrino mass read
\begin{align}
&\sum m_\nu< 0.05~\mathrm{eV} & \text{({\color{BAO}SPA + DESI~BAO}~\cite{SPT-3G:2025bzu})}\,, \nonumber\\
&\sum m_\nu^\mathrm{Backg.} < 0.06~\mathrm{eV} & \text{({\color{BAO_thispaper}SPA + DESI, this~paper})}\,, \nonumber \\ 
&\sum m_\nu^\mathrm{Pert.} < 0.68~\mathrm{eV} & \text{({\color{BAO_thispaper}SPA + DESI, this~paper})}\,, \nonumber
\end{align}
so that, within $\Lambda$CDM, the CMB+BAO limit on $\mpt$ is an order of magnitude weaker than on $\mbkg$. The former relaxes slightly with respect to the CMB-only analysis due to the slight CMB degeneracy between $\mpt$ and $\mbkg$ discussed in Ref.~\cite{Bertolez-Martinez:2024wez}. 

\subsection{Euclid forecast}\label{sec:Euclid_result}

As discussed above, full-shape matter power spectrum measurements, while being more sensitive to $\mbkg$, have the potential to pin down scale-dependent perturbations effects of neutrino masses (see \cref{fig:power-spectrum}). As we argue in \cref{sec:formalism} above, $\mpt$ is closer to the notion of the kinematic mass of a particle, because its imprint in terms of the free-streaming scale is directly linked to cosmological neutrinos not traveling at the speed of light. Therefore, we believe that measuring it is of critical importance for a robust cosmological neutrino-mass determination.

To assess the sensitivity of near-future full-shape power spectrum surveys, we carry out a forecast of photometric and spectroscopic observations from Euclid~\cite{Euclid:2024yrr}, combined with the CMB data described above.  While other near-future surveys such as the full-shape analysis of DESI~\cite{DESI:2016fyo} or LSST~\cite{LSSTDarkEnergyScience:2012kar} should achieve comparable sensitivity, we focus on Euclid as a benchmark. We follow the procedure outlined in Refs.~\cite{Audren:2012wb, Sprenger:2018tdb, Euclid:2023pxu} as implemented in \texttt{MontePython}~\cite{Brinckmann:2018cvx}. For treating non-linear scales, we assume the ``pessimistic'' scenario: in the spectroscopic analysis, $k_\mathrm{max} = 0.25\,h/\mathrm{Mpc}$ and we marginalize over the parameters $\{\sigma_v,\sigma_p\}$; in the photometric analysis, $\ell_\mathrm{max}^{WL} = 1500$, $\ell_\mathrm{max}^{GC} = 750$, $\ell_\mathrm{max}^{XC} = 750$. This choice only affects large-$k$ modes that are rather insensitive to $\mpt$ (see \cref{fig:power-spectrum}), so we expect our conclusions on the sensitivity to $\mpt$ to be robust. We generate mock data by setting the true values of cosmological parameters to their mean values of the CMB SPA data analysis and a true neutrino mass $\mbkg = \mpt = \sum m_\nu = 0.1\,\mathrm{eV}$. In the standard scenario, Euclid should measure this neutrino mass with $\sim 3\sigma$ significance~\cite{Euclid:2024imf}.

\begin{figure}
    \centering
    \includegraphics[width=\columnwidth]{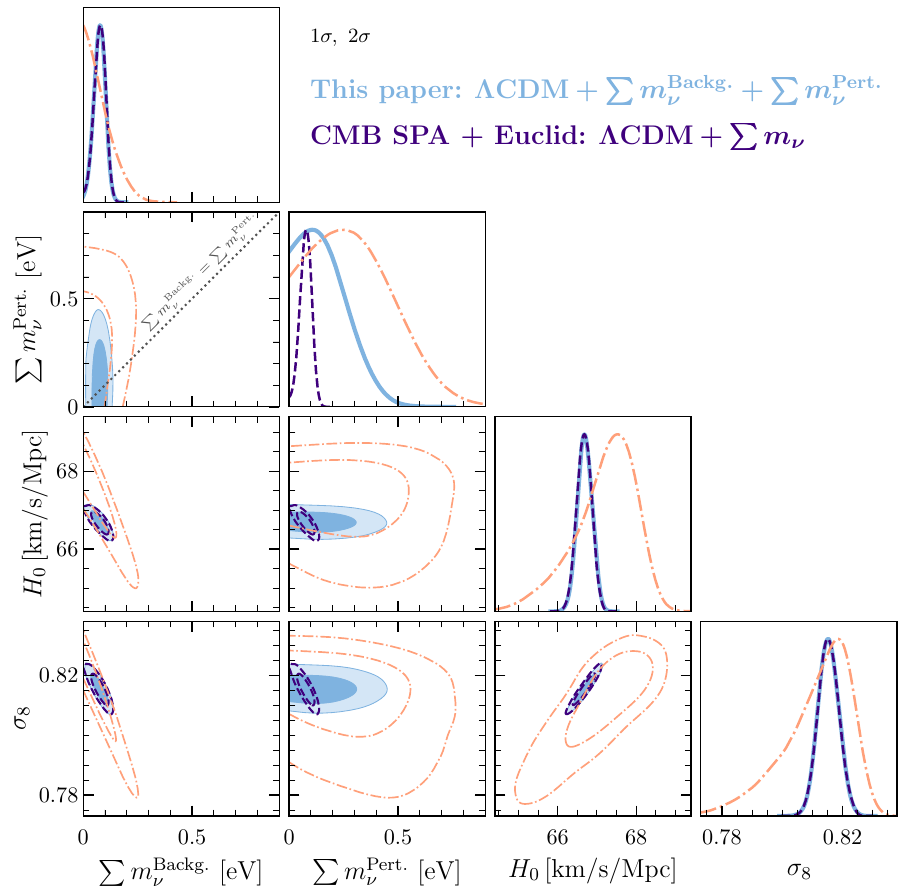}
    \caption{Projected limits on background and perturbations neutrino-mass effects from the combination of latest CMB data and the future Euclid survey with a true neutrino mass of $\sum m_\nu = 0.1~\mathrm{eV}$ (see text for details). \emph{While a neutrino-mass detection from its impact on the background evolution is achievable, robust evidence of neutrino-mass ``kinematics'' via the free-streaming scale remains an open challenge.}}
    \label{fig:SPAEuclidtriangle}
\end{figure}

\Cref{fig:SPAEuclidtriangle} shows that, while a combination of CMB and Euclid data has good sensitivity to background neutrino-mass effects, sensitivity to perturbations effects is still lacking. Even for $\sum m_\nu = 0.1\,\mathrm{eV}$, the posterior on $\mpt$ is compatible with 0 at the 1$\sigma$ level. Quantitatively, the 1$\sigma$ measurements and $95\%$ CL limits read 
\begin{align}
    &\sum m_\nu= 0.08\pm0.03~\mathrm{eV} & \text{({\color{Euclid}SPA + Euclid})}\,, \nonumber\\
    &\sum m_\nu^\mathrm{Backg.} = 0.08\pm0.03~\mathrm{eV} & \text{({\color{Euclid_thispaper}SPA+Euclid, this~paper})}\,, \nonumber \\
    &\sum m_\nu^\mathrm{Pert.} < 0.37~\mathrm{eV} & \text{({\color{Euclid_thispaper}SPA+Euclid, this~paper})}\,, \nonumber 
\end{align}
where the first value corresponds to the analysis under the assumption $\mbkg = \mpt$. The mean value of $\mbkg$ is not exactly at 0.1\,eV (the injected value in mock Euclid data) because CMB data shift the preference towards $\mbkg = 0$.

\begin{figure*}[t]
    \centering
    \includegraphics[width=1\linewidth]{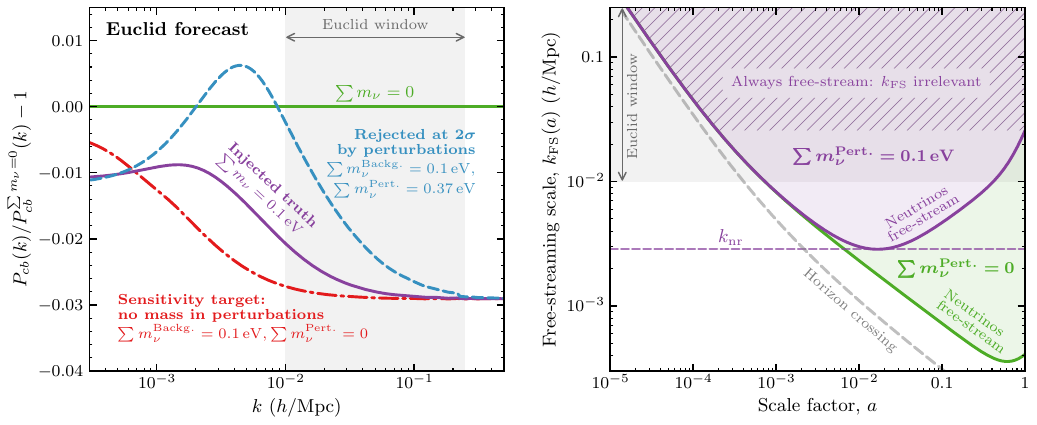}
    \caption{Left: Perturbations-induced impact of $\sum m_\nu$ on the power spectrum, for values relevant to our Euclid forecast. Right: free-streaming scale for $\mpt = 0.1\, \rm eV$. In both plots, the gray region is the Fourier-space window where a Euclid-like survey is most sensitive. \emph{For $\mpt$ close to the lower limit from oscillations, $k_{\rm nr}$ is at scales larger than the reach of galaxy surveys. For most of the observed modes, massive neutrinos always free-stream and distinguishing from $\mpt = 0$ is challenging.}}
    \label{fig:power-spectrum-euclid}
\end{figure*}

\Cref{fig:power-spectrum-euclid} shows the power-spectrum sensitivity that would be required to measure perturbations neutrino-mass effects. In other words, to distinguish $\mpt = \mbkg$ from $\mpt = 0$. In the left panel, we show the power spectrum for the value of $\sum m_\nu$ that we assume in our Euclid forecast (purple), for an increased value of $\mpt$ that is excluded by Euclid data (blue), and for the $\mpt = 0$ scenario (red) that should be ruled out to claim a non-zero measurement of $\mpt$; together with the approximate range of wavenumbers covered by Euclid. For consistency with \cref{fig:power-spectrum}, we fix $\{H_0,\, \Omega_b h^2,\, \Omega_{c}h^2,\, A_s,\,n_s,\,\tau_{\rm reio}\}$. This is not fully faithful to a data analysis that combines with CMB data, where $\theta_s$ is very well determined, but the main difference in terms of Euclid observables is on BAO, which as discussed above only probe background quantities. In the right panel, we show the free-streaming scale for $\mpt = 0.1\,\mathrm{eV}$ and $\mpt = 0$. 

As both panels of the figure show, for $\mpt = 0.1\, \rm eV$, scales much smaller than $k_{\rm nr} \simeq 3\times10^{-3}\, h/\rm Mpc$ cannot be used to probe neutrino clustering because neutrinos have always free-streamed. This discards many scales available to galaxy surveys. Only the largest scales have had some evolution with clustering neutrinos, which leads to sub-percent differences at $k \sim 10^{-2}\,h/\mathrm{Mpc}$.

These results show that current degeneracies between neutrino-mass effects and extended cosmological models, driven by current measurements mostly determining background effects, may carry over to upcoming matter power-spectrum observations. Existing tensions on the background evolution of the Universe~\cite{Schoneberg:2026eys, DESI:2025zgx} only worsen the picture. More data will be needed. Alternatively, neutrino masses may be closer to the eV scale, with the current tight limits stemming from unknown cosmological background effects. In that case, which may be accompanied by a positive detection at laboratory experiments such as KATRIN~\cite{KATRIN:2001ttj}, upcoming galaxy surveys may pin down the neutrino free-streaming scale. Quantitatively, we find that at large values of $\mpt$ the 2$\sigma$ precision of Euclid on $\mpt$ is about 0.2\,eV.

On the positive side, a detection of background neutrino-mass effects in the near future will set the target value of $\mpt$ that one should detect to confirm that the background signal is due to cosmological neutrinos not traveling at the speed of light. As \cref{fig:power-spectrum-euclid} shows, there are mostly two avenues. On the one hand, sub-percent precision at scales $k \sim 10^{-2}\,h/\mathrm{Mpc}$. On the other hand, percent-level precision at larger scales. While all these effects lie at linear scales $k \ll 0.1 \, h/\mathrm{Mpc}$, significant progress may be hindered by cosmic variance and scale-dependent galaxy bias~\cite{Senatore:2014eva}. Challenges remain.

\section{Conclusions and outlook}\label{sec:conclusions}

The absolute neutrino mass scale, directly linked to our only laboratory evidence for physics beyond the Standard Model, remains unknown. Ongoing cosmological surveys promise the sensitivity to either measure it or exclude the lower limit set by oscillations, with current data starting to show tensions. Understanding the requirements for a robust measurement is pressing.

In this work, we have extended our previous separation of background (average energy) and perturbations (imprints from neutrino speeds) effects of neutrino masses~\cite{Bertolez-Martinez:2024wez} from the CMB to matter clustering observables. Our goal has been to understand which neutrino-induced effects BAO and galaxy surveys are actually sensitive to. Our main conclusion is that, as in Ref.~\cite{Bertolez-Martinez:2024wez}, the driving constraint is on the contribution of the energy in neutrino masses to the expansion history of the Universe, rather than on the scale at which neutrinos cluster. Galaxy surveys could test that scale, although upcoming surveys may fall short. Most likely, determining the neutrino free-streaming scale remains an open challenge.

Regarding BAO, distances measured at the redshifts probed by current surveys only depend on the late-time expansion rate. BAO are therefore only sensitive to $\mbkg$. Furthermore, neutrinos contribute little to late-time expansion: tight BAO bounds only stem after combining with CMB data, from the degeneracy between neutrino masses and $H_0$ (or $\Omega_m$) within $\Lambda$CDM broken by BAO. Any changes to the background evolution that alter this degeneracy, or the CMB-BAO mismatch in matter density, affect the neutrino-mass determination.

For the matter power spectrum, the main effect of neutrino masses is a scale-independent suppression of structure growth at small scales, $k\gg k_{\rm nr}$, whose size is controlled entirely by $\mbkg$. The onset of this suppression is controlled by $\mpt$, which sets an enhancement at $k\sim k_{\rm nr} \sim 10^{-2} \,h/\mathrm{Mpc}\,\sqrt{\mpt/\mathrm{eV}}$. At this scale, matter-like clustering of neutrinos starts occurring. If this feature were to be resolved by matter surveys, the outcome would be a more robust and ``kinematic'' measurement of the neutrino mass from cosmology.

We finally confront our insights with data. We have updated the CMB analysis with Planck, ACT and SPT data, finding similar conclusions as in Ref.~\cite{Bertolez-Martinez:2024wez}: the current limit is mostly on $\mbkg$, and the limit on $\mpt$ is relaxed by a factor $\sim 3$. Adding DESI DR2 BAO data tighten the background constraint to $\mbkg<0.06\,\mathrm{eV}$, in line with the standard result; while leaving $\mpt<0.68\,\mathrm{eV}$ essentially unchanged. As in Ref.~\cite{Bertolez-Martinez:2024wez}, we conclude that models with modified expansion histories can significantly alleviate the current cosmological neutrino-mass bound.

Finally, we forecast the sensitivity of Euclid as an example of upcoming full-shape power spectrum data. If the true neutrino mass lies close to the lower limit from oscillations ($\sum m_\nu=0.1~\mathrm{eV}$), Euclid combined with the CMB would measure $\mbkg$ with $0.03\, \rm eV$ precision (68\% CL), but would only bound $\mpt<0.37\,\mathrm{eV}$ at 95\% CL, compatible with zero at 1$\sigma$. That is, the measurement of $\sum m_\nu$ expected to be delivered by the current generation of galaxy surveys is essentially a measurement of the neutrino energy density and its dilution, with the neutrino free-streaming scale being only weakly constrained. A ``kinematic'' determination of the neutrino mass would only be within reach for eV-scale masses. On the positive side, a detection of $\mbkg$ (while potentially vulnerable to the usual degeneracies) would set the target for future observations to detect the free-streaming scale. This would require sub-percent measurements of the power spectrum at scales $k \sim 10^{-2}\,h/\mathrm{Mpc}$ or percent-level precision at larger scales.

Our focus has been to isolate the effects of the neutrino free-streaming scale in matter-clustering observables. This opens several avenues of future work. As one example, this separation could be studied in conjunction with models that relax the cosmological neutrino-mass bound by departing from $\Lambda$CDM. This would provide a clear answer to the question of how much the limit on $\mbkg$ can be relaxed without modifying that on $\mpt$. As another example, future galaxy surveys or CMB lensing data could provide enough precision to determine the neutrino free-streaming scale, either by going to large scales or by measuring small scales better. Understanding the specific requirements will be key to establish a roadmap towards a robust cosmological neutrino-mass determination. To facilitate this future work, our modification of \texttt{CLASS} is publicly available, so that observables with different background and perturbations neutrino masses can be readily computed.~\github{ivan-esteban-phys/class_nu_bkg_pert}

While we patiently wait for a positive signal from laboratory experiments, cosmological inference leads the limits on the absolute neutrino mass scale. If the tension with the lower limit from oscillations grows, it may point to a non-standard neutrino sector or to the cosmological model being incomplete. If a neutrino-mass signal is found, understanding which physical effects drive the measurement will be mandatory to establish its robustness. In both scenarios, disentangling the energy stored in neutrino masses from the kinematic imprint of their speeds will be key to turn cosmological inferences into a trustworthy determination of neutrino masses.

\begin{acknowledgments}
We thank Ali Rida Khalife for his help with the CMB-SPA likelihood, and Anna Porredon and Raul Angulo for helpful comments. 

This work has been supported by the Spanish MCIN/AEI/10.13039/501100011033 through the following: SO project CEX2023-001292-S (OM), “Unit of Excellence Maria de Maeztu” award to the ICC-UB CEX2024-001451-M (JS), grants PID2023-148162NB-C22 (OM), PID2022-126224NB-C21 (JS), PID2025-169343NB-C22 (JS), PID2024-156016NB-I00 (IE) and PID2025-174203NB-I00 (IE) and by ERDF/EU. It has also been supported by the Basque Government IT1628-22 grant (IE); by the UPV/EHU EHU-N25/11 grant (IE); by the “Unit of Excellence Maria de Maeztu 2020-2023” award to the ICC-UB CEX2019-000918-M (JS), by the Office of the Vice Chancellor for Research at the University of Wisconsin-Madison, with funding from the Wisconsin Alumni Research Foundation (TB-M); and has received funding from the European Union’s Horizon Europe programme under Marie Skłodowska-Curie Actions ---Staff Exchanges (SE) grant agreement No 101086085---ASYMMETRY (OM, JS). This article has also addressed questions raised by the COST Action CA21136 - “Addressing observational tensions in cosmology with systematics and fundamental physics (CosmoVerse)”, supported by COST - “European Cooperation in Science and Technology”. 
\vspace{4\baselineskip}
\end{acknowledgments}

\bibliographystyle{JHEP.bst}
\bibliography{biblio}

\clearpage
\onecolumngrid
\appendix
\renewcommand\thefigure{\thesection\arabic{figure}}

\setcounter{figure}{0}

\section{Power spectrum}\label{app:power-spectrum}

In this Appendix, we provide more details and explicit checks of the quantitative effects of $\mbkg$ and $\mpt$ on the matter power spectrum; with an emphasis on the underlying physical processes. As in the main text, all power spectra in this Appendix are obtained by fixing the following $\Lambda$CDM parameters to their mean values of the CMB SPA data analysis~\cite{SPT-3G:2025bzu}: $\omega_b \equiv \Omega_b h^2 = 0.022398$, $\omega_c \equiv \Omega_c h^2 = 0.12028$, $\log(10^{10}A_s)=3.047$, $n_s = 0.9679$, $\tau_{\rm reio}=0.0549$, $H_0 = 67.70\,{\rm km\,s^{-1}\,Mpc^{-1}}$ (which corresponds to $100\,\theta_s = 1.04161$ for massless neutrinos). Since we fix $\omega_b$ and $\omega_c$, increasing $\mbkg$ increases the total matter energy density. Since we assume a flat Universe and we fix $H_0$, this decreases $\Omega_\Lambda$.

As discussed in the main text, we focus on the CDM+baryon power spectrum, as it is the one traced by galaxies. We mostly follow the formalism from Refs.~\cite{Ma:1995ey,Lesgourgues:2013sjj}, and we work in the comoving synchronous gauge.

\subsection{Preamble}

In this first section, we set up the relevant equations and scales. We start from the Einstein equations,
\begin{align}
k^{2}\eta-\frac{1}{2} \aH h'&=-\frac{3}{2}\left(\aH\right)^2\delta_{\rm tot}\,,\label{eq-app:Einstein-00}\\
h''+2\aH h'-2k^2\eta&=-9\left(\aH\right)^2\frac{\delta p_{\rm tot}}{\rho_{\rm tot}}\,,\label{eq-app:Einstein-ii} \\
k^2 \eta' & = \frac{3}{2} \left(\aH\right)^2 \frac{\left[(\rho + P) \theta\right]_\mathrm{tot}}{\rho_\mathrm{tot}} \,,\label{eq-app:Einstein-2} 
\end{align}
where primes denote derivatives with respect to conformal time $\tau$; $h$ and $\eta$ are the metric perturbations in the synchronous gauge; and $\rho_{\rm tot},\,P_\mathrm{tot},\,\delta p_{\rm tot}$, $\,\delta_{\rm tot} \equiv \frac{\delta \rho_\mathrm{tot}}{\rho_\mathrm{tot}}$, and $\theta_\mathrm{tot}$ are the total density, pressure, pressure perturbation, density contrast, and velocity divergence, respectively. Combining \cref{eq-app:Einstein-00,eq-app:Einstein-ii}, we obtain an equation that only involves $h$,
\begin{equation}\label{eq-app:Raychaudhuri}
    h''+\aH h' = -3\left(\aH\right)^2\left(\delta_{\rm tot}+3\frac{\delta p_{\rm tot}}{\rho_{\rm tot}}\right)\, .
\end{equation}

The power spectrum follows from the CDM+baryon overdensity
\begin{equation}
    \delta_{cb} \equiv \frac{\delta_c \rho_c + \delta_b \rho_b}{\rho_c + \rho_b} \, ,
\end{equation}
with $\delta_c$ and $\delta_b$ the CDM and baryon density contrasts, respectively; and $\rho_c$ and $\rho_b$ their background densities. Its evolution after photon decoupling is obtained from the continuity and Euler equations of both species 
\begin{align}
    \delta_c' & = - \frac{1}{2}h' \, , \label{eq-app:deltac-continuity} \\
    \delta_b' & =-\theta_b-\frac{1}{2}h'\, , \label{eq-app:deltab-continuity} \\
    \theta_b' & =-\aH\theta_b \, , \label{eq-app:deltab-Euler}
\end{align}
that can be combined as
\begin{equation}
    \dcb''+\aH\dcb' = -\frac{1}{2}h''-\frac{1}{2}\aH h'\, .
\end{equation}
Using \cref{eq-app:Raychaudhuri}, we obtain
\begin{equation}\label{eq-app:deltacb-consistent}
    \dcb'' + \aH\dcb'=\frac{3}{2}\left(\aH\right)^2\left(\delta_{\rm tot}+3\frac{\delta p_{\rm tot}}{\rho_{\rm tot}}\right)\, .
\end{equation}
We emphasize that, after baryons decouple from photons, this equation is exact. Neutrinos affect the growth of $\delta_\mathrm{cb}$ through a modified background expansion history, i.e., $a'/a$; or through direct gravitational impact, i.e., $\delta_\mathrm{tot} + 3\frac{\delta p_\mathrm{tot}}{\rho_\mathrm{tot}}$.

To compute the CDM+baryon power spectrum, $\dcb$ is first normalized so that the super-horizon comoving curvature perturbation satisfies
\begin{equation}\label{eq-app:comoving-curvature}
    \mathcal{R}(0) \equiv \lim_{\tau \rightarrow 0} \left[\eta+\aH \frac{\theta_{\rm tot}}{k^2}\right] = 1\, .
\end{equation}
The power spectrum is then given by the product of $\dcb^2$ and the primordial curvature spectrum.

\subsubsection{Massless neutrinos}
\label{sec-app:analytic_massless}

For massless neutrinos, we can approximately solve \cref{eq-app:deltacb-consistent} by noting that matter density perturbations mainly grow after matter-radiation equality (before, perturbations only grow logarithmically). The massless neutrino energy density and pressure is then suppressed with respect to that of matter, and we can solve \cref{eq-app:deltacb-consistent} by approximating $\delta_\mathrm{tot} \simeq \dcb$ and $\delta p_\mathrm{tot} \simeq 0$. I.e.,
\begin{equation}\label{eq-app:deltacb-consistent-no-nu}
    \dcb'' + \aH\dcb'=\frac{3}{2}\left(\aH\right)^2 \dcb\, .
\end{equation}
This approximation is particularly good at small $k$, as these modes enter the horizon and start evolving when the neutrino energy density is already very suppressed.

During matter domination, $a'/a = 2/\tau$ and the growing solution of \cref{eq-app:deltacb-consistent-no-nu} corresponds to $\dcb \propto \tau^2$. In terms of the scale factor, during matter domination $\tau^2 = 4a \left/\left(H_0^2 \Omega_m \right) \right.$, so that 
\begin{equation}\label{eq-app:deltacb-growth-no-nu}
    \dcb \propto \frac{a}{H_0^2 \Omega_m} \, . \qquad \text{(Matter domination, $\sum m_\nu = 0$)}
\end{equation}
If the mode enters the horizon well after matter-radiation equality, which corresponds to $k \ll 10^{-2} \, \mathrm{Mpc}^{-1} $; \cref{eq-app:Einstein-00,eq-app:deltac-continuity,eq-app:deltab-continuity,eq-app:deltab-Euler,eq-app:comoving-curvature} set the initial conditions and
\begin{equation}
\label{eq-app:dcb_lowk_analytic}
    \dcb(k, a) = -\frac{2}{5}\,a\,\frac{k^2}{H_0^2 \Omega_m} \, . \qquad \text{(Matter domination, $\sum m_\nu = 0$, small $k$)}
\end{equation}

These results get modified at late times, when the cosmological constant slows down the growth of structure. This can be parametrized as $\dcb\propto \tau^2\,g(\Omega_m, a)$, i.e.,
\begin{align}
    \dcb \propto \frac{a\, g(\Omega_m, a)}{H_0^2 \Omega_m}\, , \qquad &\text{(Matter+$\Lambda$, $\sum m_\nu = 0$)} \label{eq-app:growth_massless}\\
    \dcb(k, a) = -\frac{2}{5}\,a\,g(\Omega_m, a)\frac{k^2}{H_0^2 \Omega_m}  \, , \qquad &\text{(Matter+$\Lambda$, $\sum m_\nu = 0$, small $k$)}
\end{align}
where the growth-suppression factor today $g(\Omega_m, a=1)$ is well-approximated by~\cite{Carroll:1991mt}
\begin{equation}\label{eq-app:growth-g}
    g(\Omega_m, a=1)\simeq\frac{5\Omega_m/2}{\Omega_m^{4/7}-\Omega_\Lambda+(1+\Omega_m/2)(1+\Omega_\Lambda/70)}\, ,
\end{equation}
with $\Omega_\Lambda=1-\Omega_m$.

\subsubsection{Impact of neutrino masses: neutrino energy fraction and free-streaming scale}

Throughout this Appendix, we characterize the impact of neutrino masses in terms of the fraction of matter energy density in neutrinos
\begin{equation}
    f_\nu\equiv \frac{\rho_\nu}{\rho_m} = \frac{\rho_\nu}{\rho_c + \rho_b + \rho_\nu} \simeq \frac{\sum m_\nu / 93.14\,\mathrm{eV}}{\omega_{c} + \omega_b + \sum m_\nu / 93.14\,\mathrm{eV}} \simeq 0.075\, \frac{\sum m_\nu}{\mathrm{eV}} - 0.006 \,\left(\frac{\sum m_\nu}{\mathrm{eV}}\right)^2\, ,
\end{equation}
where the neutrino energy density $\rho_\nu$ is evaluated in the non-relativistic limit, and for the approximate value we use the energy densities from Refs.~\cite{SPT-3G:2025bzu, Mangano:2005cc}. While $f_\nu$ is technically a background quantity, we also define for convenience $f_\nu^\mathrm{Pert.}$ as the fraction of matter energy density in neutrinos if the background mass were $\sum m_\nu^\mathrm{Pert.}$.

As discussed in the main text, the kinematic impact of neutrino masses is governed by the free-streaming scale
\begin{equation}\label{eq-app:kFS}
    k_{\rm FS}(a)=\sqrt{\frac{3}{2}}\,\frac{a'/a}{c_\nu}\, ,\qquad
    c_\nu=\left\langle\frac{q}{\epsilon}\right\rangle
    =\frac{\int\dd q\, q^2\,\dfrac{q}{\epsilon}\,f(q)}{\int\dd q\, q^2 f(q)}\, ,
\end{equation}
where $c_\nu$ is the average neutrino speed as measured by comoving observers, $q$ is the comoving neutrino momentum, $\epsilon\equiv\sqrt{q^2+a^2\left(m_\nu^{\rm Pert.}\right)^2}$ with $m_\nu^{\rm Pert.}\equiv\mpt/3$, and $f(q)\propto\left(e^{q/T_{\nu,0}}+1\right)^{-1}$ is the neutrino Fermi-Dirac distribution with present temperature $T_{\nu,0}$. The prefactor $a'/a$ means that $k_\mathrm{FS}$ is inversely proportional to the comoving distance traveled by neutrinos in a Hubble time.

The evolution of $k_{\rm FS}(a)$ is shown in \cref{fig:free-streaming}. As time evolves, while neutrinos are relativistic $c_\nu$ equals the speed of light, the distance they travel in a Hubble time increases (in \cref{eq-app:kFS}, $a'/a$ decreases), and $k_{\rm FS}$ decreases. When neutrinos become non-relativistic, $c_\nu$ sharply drops to 0, the distance they travel in a Hubble time decreases, and $k_{\rm FS}$ increases. Therefore, $k_{\rm FS}$ has a minimum, $k_\mathrm{nr}$, around the time when neutrinos become non-relativistic. As \cref{fig:free-streaming} shows, modes with $k \ll k_\mathrm{nr}$ never had free-streaming neutrino perturbations, and modes with $k \gg k_\mathrm{nr}$ had free-streaming neutrino perturbations during most of their time inside the horizon. 

We can thus characterize the effects of neutrino masses on the CDM+baryon power spectrum $\Pcb$ as a function of the scale $k$ by comparing it to $k_{\rm nr}$. Below, we first show that free-streaming suppresses $\Pcb$ at $k\gg k_{\rm nr}$ by an amount set by the background (\cref{sec-app:small}), we then describe how neutrinos that stop free-streaming enhance $\Pcb$ at $k\sim k_{\rm nr}$ (\cref{sec-app:intermediate}), and we finally discuss the large-scale limit (\cref{sec-app:large-scale}).

\subsection{Small scales (\texorpdfstring{$k\gg k_{\rm nr}$}{k>>knr}): free-streaming neutrinos suppress \texorpdfstring{$\Pcb$}{Pcb}}\label{sec-app:small}

In this section, we approximately solve \cref{eq-app:deltacb-consistent} with massive neutrinos in the small-scale limit, $k\gg k_{\rm nr}$. These modes enter the horizon while neutrinos are relativistic, so that neutrinos always free-stream (see \cref{fig:free-streaming}). At small scales and low redshifts, free-streaming neutrino perturbations are suppressed with respect to matter perturbations by a factor $\sim(k_\mathrm{FS} / k)^2$~\cite{Ringwald:2004np}. Physically, velocity dispersion prevents neutrino clustering. Thus, we can neglect $\delta p_\nu$ and $\delta\rho_\nu$ in \cref{eq-app:deltacb-consistent}.

Massive neutrinos do, however, contribute to the background energy density of the Universe. Once they become non-relativistic 
\begin{equation}
    \delta_\mathrm{tot} = \frac{\delta_c \rho_c + \delta_b \rho_b+ \delta_\nu\rho_\nu}{\rho_c + \rho_b + \rho_\nu} \simeq \frac{\delta_c \rho_c + \delta_b\rho_b}{\rho_c + \rho_b + \rho_\nu} = (1-f_\nu) \dcb \, ,
\end{equation}
and \cref{eq-app:deltacb-consistent} reads
\begin{equation}\label{eq-app:deltacb-fnu}
    \dcb'' + \aH\dcb'=\frac{3}{2}\left(\aH\right)^2(1-f_\nu)\dcb\, .
\end{equation}
Comparing to the massless neutrino scenario, \cref{eq-app:deltacb-consistent-no-nu}, we see that the only effect of neutrino masses is to suppress the right-hand side by a factor $(1-f_\nu)$. Physically, massive neutrinos increase the Hubble drag, since they contribute to the energy density of the Universe; but they do not equally contribute to gravitational growth, since they free-stream. In other words, for the same Hubble drag $a'/a$, there is less gravitational pull $4\pi Ga^2\delta\rho$. More importantly, \emph{this is a background effect completely captured by a modified $\rho_\nu$}.

Solving~\cref{eq-app:deltacb-fnu} in matter domination, where $a'/a=2/\tau$ and $a\propto\tau^2$, gives a growing mode $\dcb\propto a^{p}$, with
\begin{equation}\label{eq-app:growth-exponent}
    p=\frac{\sqrt{25-24f_\nu}-1}{4}\simeq1-\frac{3}{5}f_\nu\, ,
\end{equation}
to be compared with the growing mode $\dcb\propto \tau^2\propto a$ for massless neutrinos discussed above. 

We estimate the integrated impact of this suppressed growth using arguments similar to Ref.~\cite{Lesgourgues:2013sjj} (see also Refs.~\cite{Tegmark:2005cy, Hu:1997vi, Lesgourgues:2006nd}). We assume that neutrinos instantaneously become non-relativistic at a scale factor
\begin{equation} \label{eq-app:anr}
    a_\mathrm{nr} = \frac{T_{\nu,0}}{m_\nu} \simeq 10^{-3} \frac{0.5\,\mathrm{eV}}{\sum m_\nu}\, ,
\end{equation}
i.e., when $T_\nu (a) = m_\nu$. Under this approximation, matter perturbations grow proportionally to the scale factor until $a=a_\mathrm{nr}$, and with the suppressed growth from \cref{eq-app:growth-exponent} afterwards. Continuously matching $\dcb \propto a$ with the solution of \cref{eq-app:deltacb-fnu} at $a = a_\mathrm{nr}$ also excites the decaying mode-solution, $\propto a^{-\frac{1+\sqrt{25-24 f_\nu}}{4}}\simeq a^{-\frac{3}{2}+\frac{3}{5}f_\nu}$, so that
\begin{equation}
    \dcb(a) \simeq \dcb(a_\mathrm{nr}) \left[\left(1 + \frac{6}{25}f_\nu\right) \left(\frac{a}{a_\mathrm{nr}} \right)^{1 - \frac{3}{5}f_\nu} - \frac{6}{25}f_\nu \left(\frac{a}{a_\mathrm{nr}} \right)^{-\frac{3}{2} + \frac{3}{5}f_\nu} \right] \, ,
\end{equation}
where we have expanded the pre-factors and exponents of the growing and decaying modes to first order in $f_\nu$. For $a \gg a_\mathrm{nr}$, the decaying mode is suppressed, so that 
\begin{equation}
    \dcb(a) \simeq \dcb(a_\mathrm{nr}) \left(1 + \frac{6}{25}f_\nu\right) \left(\frac{a}{a_\mathrm{nr}} \right)^{1 - \frac{3}{5}f_\nu}  \, . \qquad \text{(Matter domination, $\mbkg \neq 0$, large $k$)}
\end{equation}
The suppression of growth at late times due to the cosmological constant can be approximated by making the substitution $a \rightarrow a\,g(\Omega_m, a)$~\cite{Lesgourgues:2013sjj}, i.e,
\begin{equation}
    \dcb(a) \simeq \dcb(a_\mathrm{nr}) \left(1 + \frac{6}{25}f_\nu\right) \left[\frac{a\,g(\Omega_m,a)}{a_\mathrm{nr}} \right]^{1 - \frac{3}{5}f_\nu}  \, . \qquad \text{(Matter+$\Lambda$, $\mbkg \neq 0$, large $k$)}
\end{equation}
Since we are comparing with a massless-neutrino scenario where $\dcb (a) = \dcb(a_\mathrm{nr}) \frac{a\,g(\Omega_m,a)}{a_\mathrm{nr}}$, see \cref{eq-app:growth_massless}, we get the following suppression in the CDM+baryon power spectrum $\Pcb \propto \dcb^2$,
\begin{equation}
    \frac{\Pcb (\mbkg \neq 0)}{\Pcb (\mbkg = 0)}\simeq \left(1 + \frac{6}{25}f_\nu\right)^2 \left[\frac{g(\Omega_m, a)}{g(\Omega_m^0, a)}\right]^2 \left[ \frac{a\,g(\Omega_m)}{a_\mathrm{nr}}\right]^{-\frac{6}{5}f_\nu} \, , \qquad \text{(Matter+$\Lambda$, large $k$)}
\end{equation}
where $\Omega_m^0$ refers to the massless neutrino model, smaller than $\Omega_m$ because non-zero neutrino masses increase the total matter density. Quantitatively, $\Omega_m = \Omega_m^0/(1-f_\nu)$. The physical impact is that an increased neutrino energy density delays the onset of $\Lambda$ domination, reducing its suppression of structure growth. At zero redshift, using the approximate expressions of $g(\Omega_m)$ and $a_\mathrm{nr}$ from \cref{eq-app:growth-g,eq-app:anr}, we obtain
\begin{equation}
    \frac{\Pcb (\mbkg \neq 0)}{\Pcb (\mbkg = 0)}\approx 1 -5f_\nu\, , \qquad \text{(Matter+$\Lambda$, large $k$, $a$=1)}
\end{equation}
an approximate expression that we have verified numerically to hold well for $\mbkg \gtrsim 0.3\,\mathrm{eV}$, as we show below. This is different from the $\sim 1-8f_\nu$ suppression from, e.g., Refs.~\cite{Hu:1997mj,Lesgourgues:2013sjj} because they compare the \emph{total} matter power spectrum, suppressed with respect to $\Pcb$ by $(1-f_\nu)^2$; at fixed $\Omega_m$, so that the baryon and/or CDM density gets reduced when the neutrino mass increases, introducing further effects.

\begin{figure}[hbtp]
    \centering
    \includegraphics[width=0.495\linewidth]{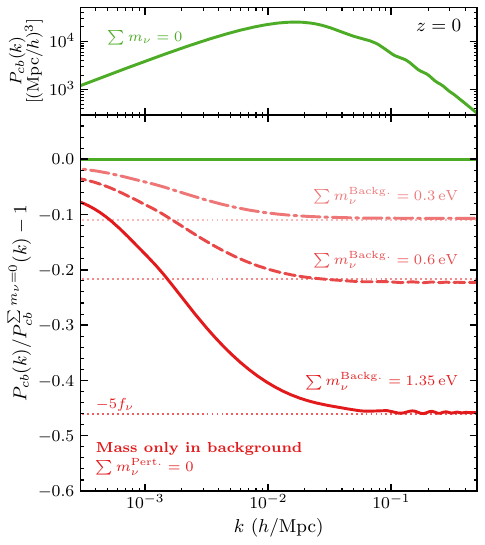}
        \includegraphics[width=0.495\linewidth]{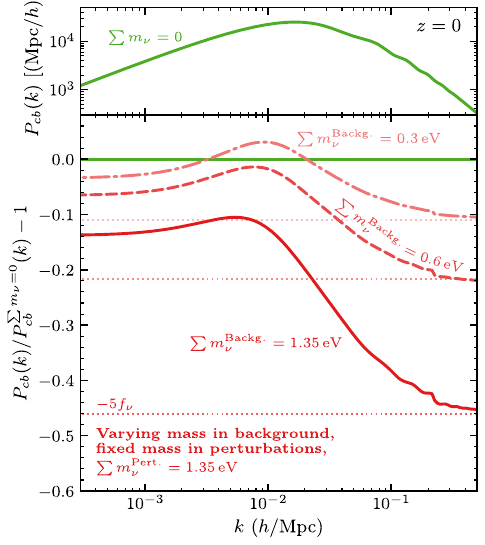}
    \caption{Ratio of the CDM+baryon power spectrum at $z=0$ among $\mbkg \neq 0$ and $\mbkg=0$, for increasing $\mbkg$. We fix $\mpt=0$ (left) and $\mpt=1.35\,$eV (right). Dotted lines show the $\sim 1-5 f_\nu$ small-scale suppression. Upper panels show the power spectrum for $\sum m_\nu=0$.}
    \label{fig-app:varying-mbkg}
\end{figure}

As discussed above, this suppression is a background effect, strictly due to the Hubble drag being larger than that of a Universe with massless neutrinos. More precisely, the existence of a suppression at small scales implies the existence of \emph{a} free-streaming scale (i.e., $\mpt$ not being arbitrarily large), but the size of the suppression is entirely captured by the background. This is shown in \cref{fig-app:varying-mbkg}, where we vary $\mbkg$ at fixed $\mpt=0$ (left panel) or $\mpt = 1.35\,\mathrm{eV}$ (right panel); we also show the approximate $1 - 5 f_\nu$ suppression. In all the curves there is a free-streaming scale: $\sim 10^{-2} \, h/\mathrm{Mpc}$ in the right panel and the Hubble horizon in the left panel (for $\mpt = 0$, neutrinos free-stream as soon as the perturbation crosses the horizon); but the size of the large-$k$ suppression is independent of it. In conclusion, $\mpt$ affects the suppression of the small-scale power spectrum not through its magnitude, but through the scale below which suppression occurs.

\subsection{Intermediate scales (\texorpdfstring{$k\sim k_{\rm nr}$}{k~knr}): clustering neutrinos, growth enhancement}\label{sec-app:intermediate}

In this section, we discuss modes with $k \sim k_\mathrm{nr}$, that separate the free-streaming and clustering regions in $k$ space. For these modes, neutrino perturbations behave as a clustering component for some time after horizon crossing (see \cref{fig:free-streaming}), boosting the power spectrum with respect to the massless neutrino scenario (see Ref.~\cite{Hu:1997vi} for additional analytic insight).

\begin{figure}
    \centering
    \includegraphics[width=0.5\linewidth]{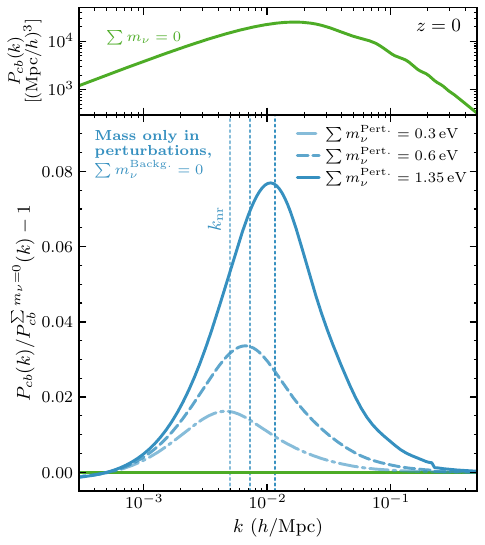}
    \caption{Ratio of $\Pcb$ at $z=0$ for increasing $\mpt$, with $\mbkg=0$, to that with $\sum m_\nu=0$. Vertical lines mark $k_{\rm nr}$, the minimum of \cref{eq-app:kFS}. The upper panel shows $\Pcb$ for $\sum m_\nu=0$.}
    \label{fig-app:varying-mpert}
\end{figure}

\Cref{fig-app:varying-mpert} isolates the enhancement from clustering by setting $\mbkg = 0$ and varying $\mpt$. As the figure explicitly shows, the size and scale of the enhancement both depend on perturbations quantities. Numerically, we find the strongest enhancement at
\begin{equation}\label{eq-app:cluster-enhancement}
    \frac{\Pcb(\mbkg = 0,\, \mpt \neq 0) }{\Pcb (\sum m_\nu = 0)}(k\simeq0.9\,k_{\rm nr})\simeq\left(1+0.75\,f_\nu^\mathrm{Pert.}\right)\, .
\end{equation}

\subsection{Large scales (\texorpdfstring{$k\ll k_{\rm nr}$}{k<<knr}): suppression of the power spectrum}\label{sec-app:large-scale}

Finally, in this section we solve for modes that enter the horizon after neutrino perturbations became non-relativistic, $k\ll k_{\rm nr}$. To obtain the low-$k$ asymptote of the power spectrum and understand its physical origin, we obtain analytic solutions for $\dcb$ in the super-horizon limit $k\tau\ll 1$, with $\tau$ conformal time. We focus on the scenarios shown in \cref{fig:power-spectrum}: standard massive neutrinos, $\sum m_\nu = \mbkg = \mpt$; mass only in perturbations, $\mpt>0$ and $\mbkg = 0$; and mass only in background, $\mbkg>0$ and $\mpt = 0$.

\subsubsection{Standard scenario, \texorpdfstring{$\sum m_\nu=\mbkg=\mpt$}{mnu = mbkg = mpt}}

To solve for the evolution of $\dcb$, we have to supplement the Einstein equations, \cref{eq-app:Einstein-00,eq-app:Einstein-2}; and the continuity and Euler equations for CDM and baryons, \cref{eq-app:deltac-continuity,eq-app:deltab-continuity,eq-app:deltab-Euler}; with the evolution equations for the neutrino density contrast and velocity divergence, \cref{eq:delta,eq:theta} in the main text. For massive neutrinos and small enough $k \ll k_\mathrm{nr}$, modes enter the horizon when neutrinos are already non-relativistic, so $w_\nu=c_{\rm ad}^2=c_{\rm eff}^2=\sigma_\nu=0$. The evolution equations for neutrinos then read
\begin{align}
    \delta_\nu'&=-\frac{1}{2}h'-\theta_\nu\, , \label{eq-app:deltanu-continuity}\\
    \theta_\nu'&=-\aH\theta_\nu\, .\label{eq-app:deltanu-euler}
\end{align}
We solve \cref{eq-app:Einstein-00,eq-app:Einstein-2,eq-app:deltac-continuity,eq-app:deltab-continuity,eq-app:deltab-Euler,eq-app:deltanu-continuity,eq-app:deltanu-euler} during matter domination, so that $a'/a = 2/\tau$, with the ansatz
\begin{align}
\delta_c & = A \, k^2 \tau^2 \, ,& h & = B k^2 \tau^2 \, ,& \delta_b & = C k^2 \tau^2 \, , \label{eq-app:ansatz_std_1}\\
\theta_b & = D \, k^2 \tau \, ,& \eta & = E + F k^2 \tau^2 \, ,& \delta_\nu & = G k^2 \tau^2 \, , \label{eq-app:ansatz_std_2}\\
\theta_\nu & = I \, k^2 \tau \, ,  \label{eq-app:ansatz_std_3}
\end{align}
together with the normalization condition \cref{eq-app:comoving-curvature}. (Technically, this provides the dominant growing mode. The generality of this procedure can be understood as follows: \cref{eq-app:Einstein-00,eq-app:Einstein-2,eq-app:deltac-continuity,eq-app:deltab-continuity,eq-app:deltab-Euler,eq-app:deltanu-continuity,eq-app:deltanu-euler}, with $E \neq 0$ set by the normalization condition, is a system of inhomogeneous linear differential equations. The general solution is a combination of the general solution to the homogeneous equations with $E = 0$, that decays because the initial condition does not excite any mode; and a particular solution, that we find with the ansatz above).

This (together with $\delta p_\nu = 0$) leads to a system of algebraic equations that can be readily solved, giving
\begin{equation}
    \dcb \equiv \frac{\delta_c \rho_c + \delta_b \rho_b}{\rho_c + \rho_b} = -\frac{1}{10} k^2 \tau^2 \, ,
\end{equation}
the same solution as for massless neutrinos, see \cref{eq-app:dcb_lowk_analytic,sec-app:analytic_massless} above. Physically, while massive neutrinos increase the amount of clustering, they also increase Hubble friction. Both effects cancel, giving the same small-$k$ growth. From a different perspective, since all species (CDM, baryons and neutrinos) evolve equally, all density contrasts are equal.

In conclusion, at a fixed conformal time (equivalently, in matter domination, at a fixed conformal Hubble rate $a'/a=2/\tau$), the CDM+baryon density contrast $\dcb$ at $k\ll k_{\rm nr}$ is independent of neutrino masses. The effect of neutrino masses comes when computing the power spectrum \emph{at fixed scale factor}. Using $\tau^2 = 4a / \left(H_0^2 \Omega_m\right)$, we find 
\begin{equation}
    \dcb(k, a) = -\frac{2}{5} a\frac{k^2}{H_0^2 \Omega_m} = -\frac{2}{5} a\frac{k^2}{H_0^2 \Omega_m^0} (1 - f_\nu)\,, \qquad \text{(Matter domination, $\sum m_\nu \neq 0$, small $k$)} 
\end{equation}
where $\Omega_m^0 = \Omega_m (1-f_\nu)$ refers to the massless neutrino model, smaller than $\Omega_m$ because non-zero neutrino masses increase the total matter density. Consequently, comparing with \cref{eq-app:dcb_lowk_analytic}, we find that the power spectrum with massive neutrinos is suppressed with respect to the power spectrum with massless neutrinos by
\begin{equation}\label{eq-app:global-suppression}
    \frac{\Pcb(a, \sum m_\nu \neq 0)}{\Pcb\left(a, \sum m_\nu = 0\right)} = (1-f_\nu)^2 \, \, .  \qquad \text{(Matter domination, small $k$)} 
\end{equation}
Physically, an increased neutrino mass increases $\Omega_m$, making the Universe younger, so that perturbations have less time to grow.

This result holds in matter domination. At late times, the growth is suppressed by $g(\Omega_m,a)$, \cref{eq-app:growth-g}. Since we fix $H_0$, increasing $\mbkg$ increases $\Omega_m$ and decreases $\Omega_\Lambda$, so that growth is less suppressed in the massive scenario. Therefore, today,
\begin{equation}\label{eq-app:global-suppression-z0}
    \frac{\Pcb(\sum m_\nu \neq 0)}{\Pcb\left(\sum m_\nu = 0\right)} = (1-f_\nu)^2\left[\frac{g(\Omega_m,a=1)}{g(\Omega_m^0,a=1)}\right]^2\simeq(1-1.54f_\nu) \, . \qquad \text{(Matter+$\Lambda$, small $k$, $a$=1)}
\end{equation}

\begin{figure}
    \centering
    \includegraphics[width=0.495\linewidth]{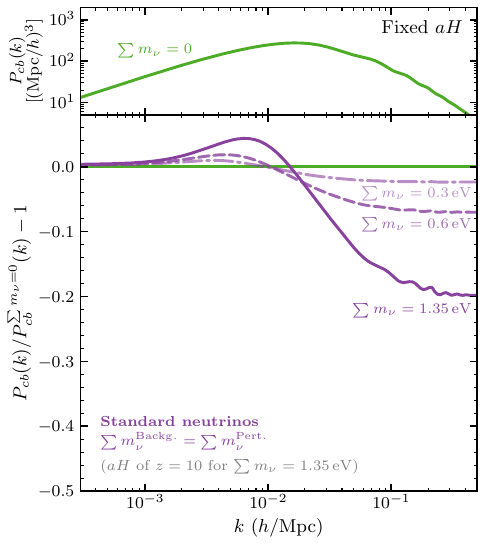}
    \includegraphics[width=0.495\linewidth]{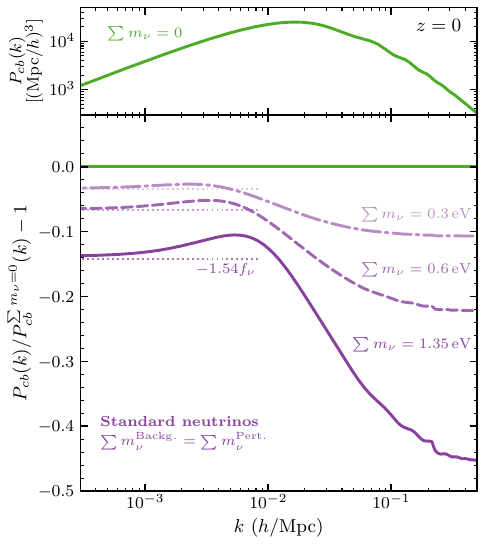}
    \caption{Ratio of $\Pcb$ with standard neutrinos, $\sum m_\nu=\mbkg=\mpt$, to that with massless neutrinos. \emph{Left:} at a fixed conformal Hubble rate $aH=a'/a$, that of $z=10$ for $\sum m_\nu=1.35\,$eV. \emph{Right:} at $z=0$; dotted lines show the large-scale suppression of \cref{eq-app:global-suppression-z0}. Upper panels show $\Pcb$ for $\sum m_\nu=0$.}
    \label{fig-app:global-suppression}
\end{figure}

\Cref{fig-app:global-suppression} shows these effects. In the left panel, we plot the power spectrum for $\mbkg=\mpt =\sum m_\nu\neq 0$, at a fixed conformal Hubble rate $a'/a$ that corresponds to $z=10$ for $\sum m_\nu=1.35\,$eV (deep in matter domination). At large scales (small $k$), the power spectrum is independent of $\sum m_\nu$. In the right panel, we plot the power spectrum at fixed redshift. At large scales, the suppression agrees very well with \cref{eq-app:global-suppression-z0} (dotted lines).

\subsubsection{Mass only in perturbations: \texorpdfstring{$\mbkg=0$ and $\mpt>0$}{mbkg =0 and mpt>0}}
The discussion in this scenario is identical to that in \cref{sec-app:analytic_massless} above: if $\mbkg = 0$, at late times the massless neutrino energy density is suppressed with respect to that of matter, and the power spectrum can be obtained neglecting neutrino effects. Since we are considering the small-$k$ limit, modes enter the horizon very late, and this approximation is particularly good. We thus find that, at small $k \ll k_\mathrm{nr}$, the matter power spectrum coincides with that of massless neutrinos. \Cref{fig:power-spectrum} confirms this.

\subsubsection{Mass only in background: \texorpdfstring{$\mbkg>0$ and $\mpt=0$}{mbkg >0 and mpt=0}}\label{sec-app:large-scale-enhancement}
In this scenario, we proceed as in the standard scenario above but with modified equations for the evolution of neutrino perturbations. In particular, we use \cref{eq:delta,eq:theta} in the main text with $w_\nu=c_{\rm ad}^2 = 0$, since the background is massive; and $c_{\rm eff}^2=1/3$, $\sigma_\nu\neq0$, since perturbations are massless. The evolution equations for neutrino perturbations then read
\begin{align}
    \delta_\nu'&=-\frac{1}{2}h'-\theta_\nu-\aH\left(\delta_\nu+3\aH\frac{\theta_\nu}{k^2}\right)\, , \label{eq-app:deltanu-continuity-massive} \\
    \theta_\nu'&=\frac{1}{3}k^2\delta_\nu-k^2\sigma_\nu\, , \label{eq-app:deltanu-massive-euler} \\
    \sigma_\nu'&= \frac{2}{15}h'+\frac{4}{5}\eta'\, \label{eq-app:deltanu-massive-sigma}.
\end{align}
The equation for $\sigma_\nu$ is the quadrupole of the Boltzmann hierarchy of massless neutrinos~\cite{Ma:1995ey}, $\sigma_\nu'=\frac{4}{15}\theta_\nu-\frac{3}{10}kF_{\nu3}+\frac{2}{15}h'+\frac{4}{5}\eta'$, where we neglect the first two terms because they are suppressed by higher powers of $k$. 

As in the standard scenario above, we solve \cref{eq-app:Einstein-00,eq-app:Einstein-2,eq-app:deltac-continuity,eq-app:deltab-continuity,eq-app:deltab-Euler,eq-app:deltanu-continuity-massive,eq-app:deltanu-massive-euler,eq-app:deltanu-massive-sigma} during matter domination, so that $a'/a = 2/\tau$. Our ansatz now reads
\begin{align}
\delta_c & = A \, k^2 \tau^2 \, ,& h & = B k^2 \tau^2 \, ,& \delta_b & = C k^2 \tau^2 \, , \\
\theta_b & = D \, k^2 \tau \, ,& \eta & = E + F k^2 \tau^2 \, ,& \delta_\nu & = G k^2 \tau^2 + \mathcal{O}(k^4 \tau^4) \, , \\
\theta_\nu & = I \, k^2 \tau  + L k^4 \tau^3 + \mathcal{O}(k^6 \tau^5)\, , & \sigma_\nu & = J k^2 \tau^2 + \mathcal{O}(k^4) \, .
\end{align}
There are two main differences with respect to the ansatz in the standard scenario, \cref{eq-app:ansatz_std_1,eq-app:ansatz_std_2,eq-app:ansatz_std_3}. On the one hand, we include an $\mathcal{O}(k^4)$ term in $\theta_\nu$, which enters the neutrino continuity equation via the term $-3\left(\aH\right)^2\theta_\nu/k^2$ at the same order as $h'$. On the other hand, the evolution of neutrino perturbations is not analytic, and we have to expand in $k\tau$ to obtain an analytic low-$k$ limit.

\begin{figure}
    \centering
    \includegraphics[width=0.5\linewidth]{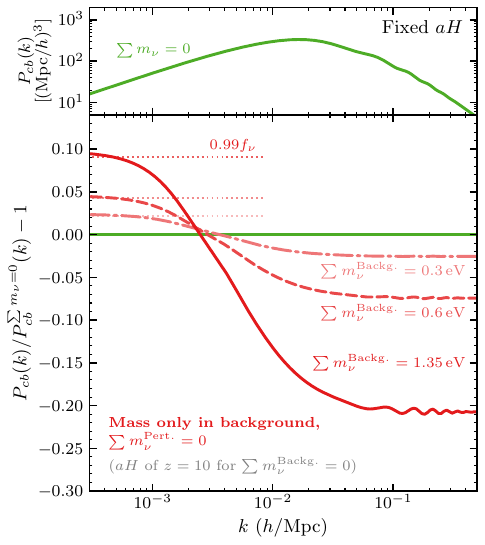}
    \caption{Ratio of $\Pcb$ with mass only in the background, $\mbkg$ and $\mpt=0$, to that with massless neutrinos, at a fixed conformal Hubble rate $aH=a'/a$, that of $z=10$ for $\mbkg=0$. Dotted lines show the large-scale enhancement $1+\frac{99}{100}f_\nu$, from \cref{eq-app:large-scale-mbkg-enhancement}. The upper panel shows $\Pcb$ for $\sum m_\nu=0$.}
    \label{fig-app:Pk-fixed-aH-varmbkg}
\end{figure}

As in the standard scenario above, this ansatz together with the normalization condition in \cref{eq-app:comoving-curvature} leads to a system of algebraic equations. To solve them, we use~\cite{Bertolez-Martinez:2024wez}
\begin{equation} \label{eq:dp_nu}
    \frac{\delta p_\mathrm{tot}}{\rho_\mathrm{tot}} = \frac{\delta p_\nu}{\rho_\mathrm{tot}} = c_s^2\frac{\delta \rho_\nu}{\rho_\mathrm{tot}} = c_s^2 f_\nu \delta_\nu = \left[ c_\mathrm{eff}^2 + (c_\mathrm{eff}^2-c_\mathrm{ad}^2) 3\aH \frac{\theta_\nu}{k^2\delta_\nu} \right]f_\nu \delta_\nu = \frac{1}{3} f_\nu \left( \delta_\nu + 3 \aH \frac{\theta_\nu}{k^2}\right) \, .
\end{equation}
The resulting system can be solved order-by-order in $k$, giving
\begin{equation}
    \dcb = -\frac{4(5+3f_\nu)}{(8-3f_\nu)(25+12f_\nu)}k^2\tau^2\, .
\end{equation}
Comparing with the massless-neutrino solution $\dcb = - \frac{1}{10}k^2\tau^2$, we find that at fixed conformal time (equivalently in matter domination, at a fixed conformal Hubble rate $a'/a = aH$) the power spectrum is enhanced by a factor
\begin{equation}
\label{eq-app:large-scale-mbkg-enhancement}
    \left[\left.\frac{4(5+3f_\nu)}{(8-3f_\nu)(25+12f_\nu)}\right/ \frac{1}{10}\right]^2 = 1+\frac{99}{100}f_\nu+\mathcal{O}(f_\nu^2) \, .
\end{equation}
\Cref{fig-app:Pk-fixed-aH-varmbkg} shows this enhancement fixing the conformal Hubble rate that corresponds to $z=10$ for $\mbkg =0$ (deep in matter domination). 

When we compare power spectra at fixed scale factor, the increased $\Omega_m$ introduces the same suppression as in \cref{eq-app:global-suppression-z0} above. Altogether,
\begin{equation}
    \frac{\Pcb(\mbkg \neq 0, \mpt=0)}{\Pcb\left(\sum m_\nu = 0\right)} \simeq(1-0.55f_\nu) \, . \qquad \text{(Matter+$\Lambda$, small $k$, $a$=1)}
\end{equation}
This is seen in \cref{fig:power-spectrum} in the main text, where the red curve is enhanced at $k\ll k_{\rm nr}$ with respect to the purple curve, but still below the green one.

In order to understand the physical origin of this enhancement, we first follow the growth of $\dcb$, \cref{eq-app:deltacb-consistent}. We can obtain the sourcing term on the right-hand side by substituting the particular solution in our ansatz, and we find 
\begin{align}
    \delta_\nu+3\dfrac{\delta p_\nu}{\rho_\nu} &= \dcb\, ,\\
    \delta_{\rm tot}+3\dfrac{\delta p_{\rm tot}}{\rho_{\rm tot}} &= (1-f_\nu)\dcb+f_\nu\left(\delta_\nu+3\frac{\delta p_\nu}{\rho_\nu}\right)  = \dcb\, .
\end{align}
I.e., \emph{the sourcing term for $\dcb$ does not change with respect to the standard scenario when we introduce neutrinos with $\mbkg>0$ and $\mpt=0$}. Thus, structure still grows as $\dcb\propto \tau^2$ and the origin of the enhancement in \cref{eq-app:large-scale-mbkg-enhancement} is \emph{not} a modified growth rate induced by neutrino masses. (This result is not a coincidence: from the neutrino continuity and Euler equations at lowest order in $k$, \cref{eq-app:deltanu-continuity-massive,eq-app:deltanu-massive-euler}; together with the CDM continuity equation, \cref{eq-app:deltac-continuity}; it follows that $\delta_\nu'+3\aH\frac{\delta p_\nu}{\rho_\nu}=\delta_c'$. If neutrino and CDM density contrasts evolve as $\delta\propto a$ as in our ansatz, then $\delta'=\aH \delta$ and therefore $\delta_\nu +3\frac{\delta p_\nu}{\rho_\nu} = \delta_c$.)

Instead, the origin of the enhancement can be understood if we follow the evolution of $\delta_\nu$. From \cref{eq:dp_nu} and the solution from our ansatz, we find $\delta p_\nu > 0$. Therefore, since $\delta_\nu+3\dfrac{\delta p_\nu}{\rho_\nu}$ does not change compared to the standard scenario, $\delta_\nu$ must get reduced. Indeed, we find $\delta_\nu=\frac{7+12f_\nu}{8(5+3f_\nu)}\dcb\simeq\frac{7}{40}\dcb$, compared to $\delta_\nu = \dcb$ in the standard scenario. Since the normalization condition \cref{eq-app:comoving-curvature} fixes the super-horizon gravitational potential that is sourced by the total density contrast, a smaller density contrast in the neutrino sector implies that the density contrast in the CDM+baryon sector must be higher, which enhances $\Pcb$.

We finally comment on an apparent paradox: we have found that the small-$k$ asymptote of the CDM+baryon power spectrum is different if $\mpt \neq 0$ or $\mpt = 0$. This seems to be in contradiction with the fact that, for adiabatic perturbations, the $k\rightarrow0$ limit should be independent of perturbations quantities. However, the power spectrum vanishes in this limit, $\Pcb\propto (k\tau)^4\to0$; and it still vanishes if $\mpt \neq 0$, so $\mpt$ does not change the $k \rightarrow 0$ limit of $\Pcb$ and adiabaticity holds. We only see an effect because we plot the ratio of $\Pcb$ with respect to the massless scenario: the \emph{rate} at which the perturbations-independent $k \rightarrow 0$ limit is reached does depend on $\mpt$. In any case, at $k\lesssim a'/a$ the observed galaxy clustering receives relativistic corrections, so that $\Pcb$ alone is not the observable on these scales~\cite{Jeong:2011as,Yoo:2009au, Challinor:2011bk, Bonvin:2011bg}; and the large-scale modes discussed here correspond to correlation functions between galaxies at distances as large as the Hubble horizon itself, far beyond the reach of any realistic galaxy survey, present or future.

\section{Full results of the statistical analysis}
\label{sec:app_full_analysis}

In this Appendix, we provide the full results of our statistical analysis described in the main text.

\Cref{tab:priors} contains the priors on the cosmological parameters over which we scan, following the method used to obtain the combined CMB results by the SPT collaboration~\cite{SPT-3G:2025bzu}.

\begin{table}[h!t]
\centering
\setlength{\tabcolsep}{10pt}
\renewcommand{\arraystretch}{1.5}
\resizebox{\textwidth}{!}{
\begin{tabular} {c|c c c c c c c c}
Parameter & {$\log(10^{10} A_\mathrm{s})$} & {$n_\mathrm{s}   $} & {$100\theta_\mathrm{s}$} & {$\omega_\mathrm{b}$} & {$\omega_\mathrm{cdm}$} & {$\tau_\mathrm{reio}$} & {$\sum m_\nu^\mathrm{Backg.}~\mathrm{[eV]}$} & {$\sum m_\nu^\mathrm{Pert.}~\mathrm{[eV]}$} \\
\midrule 
Prior & $\mathcal{U}[1.61, 3.91]$ & $\mathcal{U}[0.8, 1.2]$ & $\mathcal{U}[0.5, 10]$ & $\mathcal{U}[0.005, 0.1]$ & $\mathcal{U}[0.001, 0.99]$ & $\mathcal{N}[0.051, 0.006]$ & $\mathcal{U}[0.0, 3.0]$  & $\mathcal{U}[0.0, 3.0]$ \\ 
\end{tabular}}
\caption{Cosmological parameters that we scan over, and their corresponding priors. $\mathcal{U}[a,b]$ denotes a uniform distribution with lower limit $a$ and upper limit $b$, and $\mathcal{N}[\mu,\sigma]$ is a normal distribution of mean $\mu$ and standard deviation $\sigma$. They match the ones used in Ref.~\cite{SPT-3G:2025bzu}.} 
\label{tab:priors}
\end{table}

\begin{figure*}
    \centering
    \includegraphics[width=\linewidth]{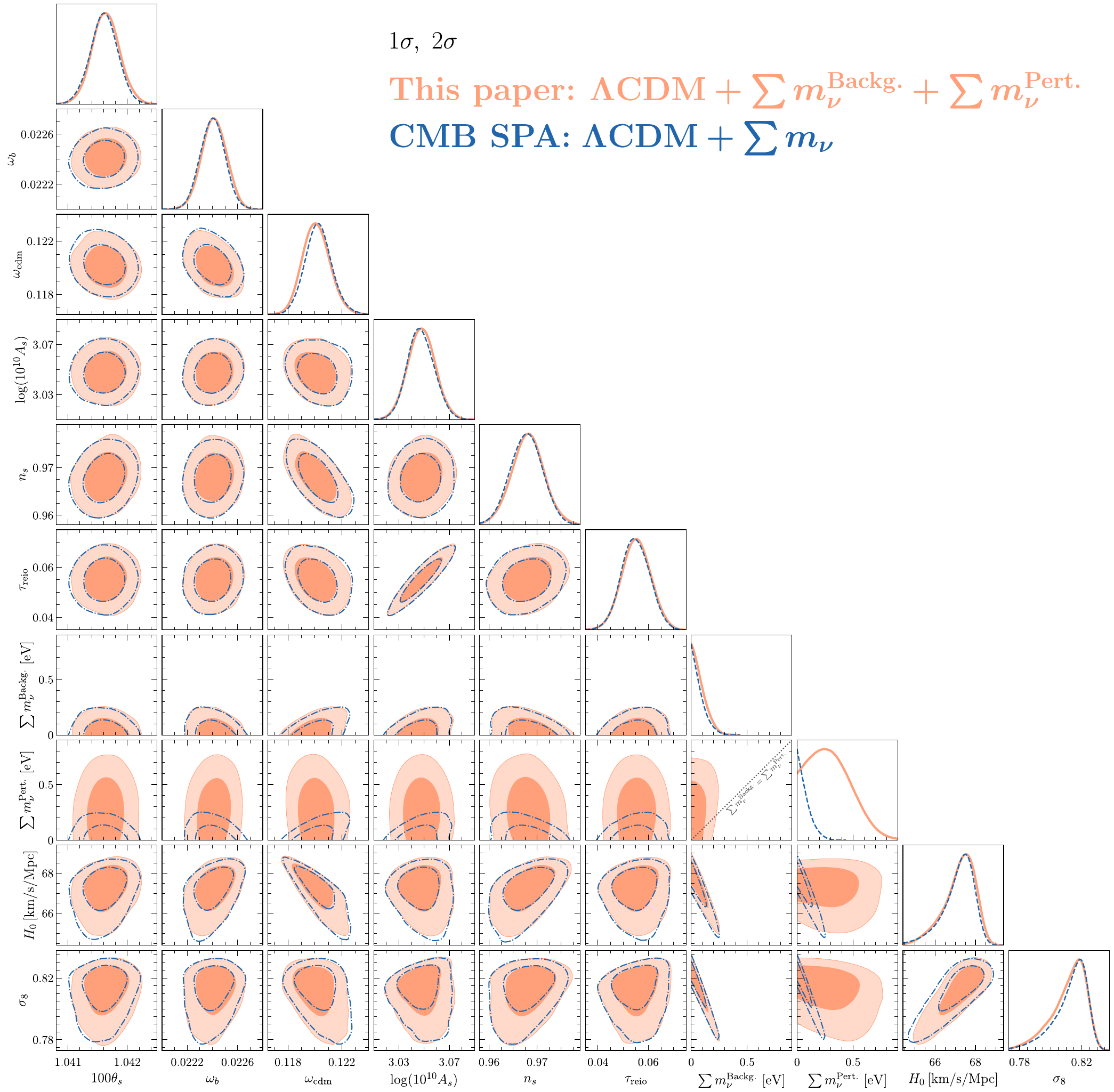}
    \caption{CMB $1\sigma$ and $2\sigma$ credible regions for all parameters in our analysis, together with individual posterior probabilities. Dashed lines correspond to the standard results, where neutrino-mass effects are not split between background and perturbations. In each subfigure, unshown parameters are marginalized over.}
    \label{fig:fullSPA}
\end{figure*}

\begin{figure*}
    \centering
    \includegraphics[width=\linewidth]{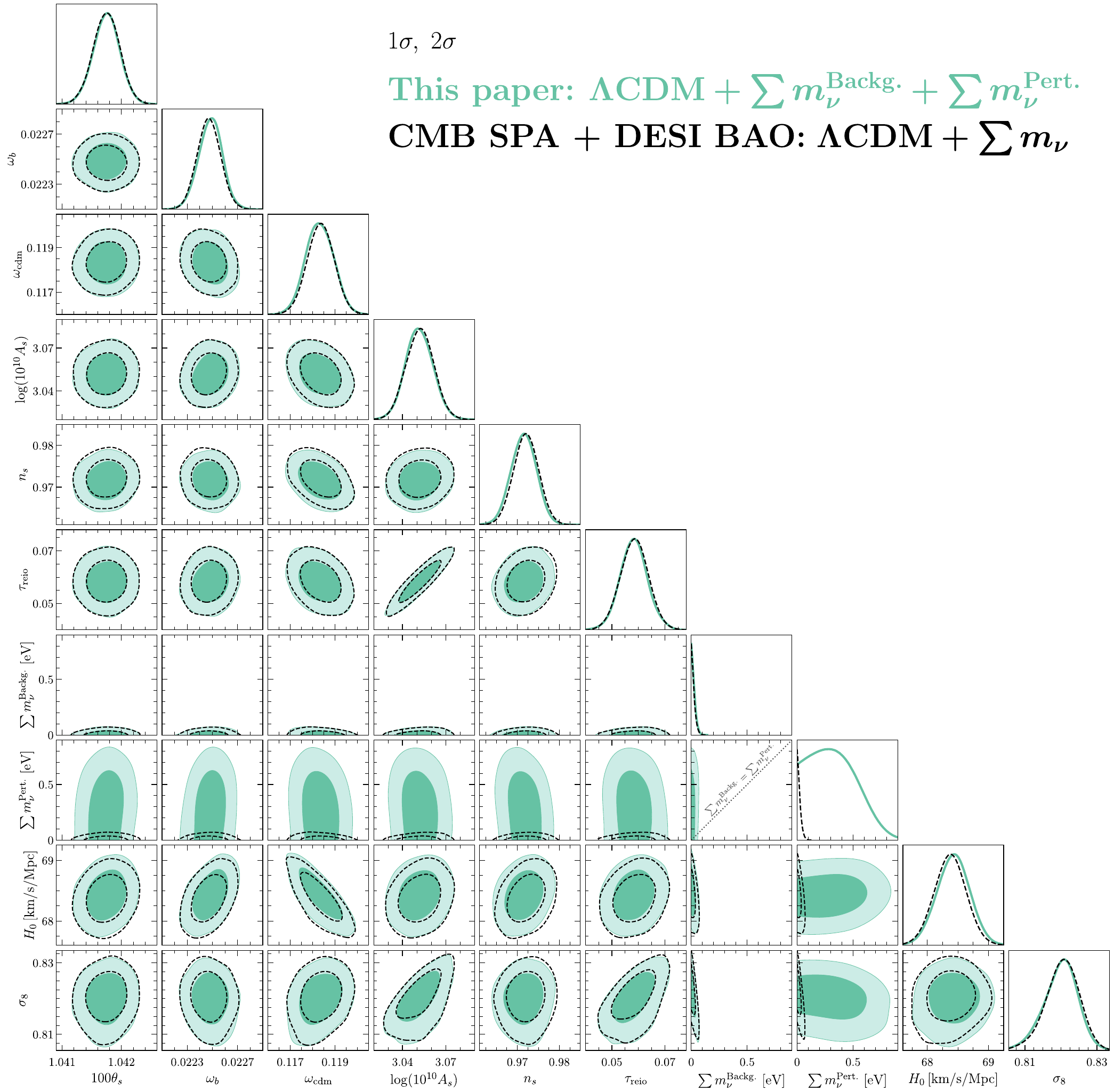}
    \caption{CMB+BAO $1\sigma$ and $2\sigma$ credible regions for all parameters in our analysis, together with individual posterior probabilities. Dashed lines correspond to the standard results, where neutrino-mass effects are not split between background and perturbations. In each subfigure, unshown parameters are marginalized over.}
    \label{fig:fullSPADESI}
\end{figure*}

\Cref{fig:fullSPA,fig:fullSPADESI} show the 1D posterior probabilities and 2D credible regions for all parameters in our analysis, for CMB SPA and its combination with DESI BAO data. We also include the posteriors on the derived parameters $H_0$ and $\sigma_8$, as they show the largest degeneracies with neutrino masses. Where applicable, all posteriors are well-contained within their priors, and the convergence of the MCMC run is determined by an $R-1\leq 0.02$ Gelman-Rubin test~\cite{Lewis:2013hha,10.1214/ss/1177011136}.

\subsection{Detailed neutrino-mass results}

\Cref{tab:resultCOB_spa,tab:resultCOB_spadesi,tab:resultCOB_spaeuclid} contain the 68\%, 95\% and 99\% CL measurements or upper bounds on neutrino masses, both in the standard scenario and if we separate background and perturbations effects.

In all cases, $\mbkg$ closely follows the standard result, emphasizing that both CMB and matter-based observables constrain mainly the average energy density evolution in the neutrino species. Instead, perturbations effects that include the free-streaming scale are not measured by BAO data, but they could potentially be measured by future CMB or power spectrum surveys. Nevertheless, as seen in \cref{tab:resultCOB_spaeuclid}, for $\sum m_\nu \sim 0.1\,\mathrm{eV}$ Euclid will not be able to detect $\mpt \neq 0$. Higher values of the true neutrino mass or other complementary surveys might be able to succeed even for the smallest neutrino masses.

\clearpage
\begingroup
\setlength{\tabcolsep}{10pt}
\renewcommand{\arraystretch}{1.8}
\begin{table}[ht]
    \centering
    \textbf{Planck + ACT + SPT}
    
    \begin{tabular}{cccc}
        \toprule
        Mass type& $68\%$ {CL} & {$95\%$} {CL} & {$99\%$} {CL} \\
        \midrule
        $\boldsymbol{\sum m_\nu}$ & $<0.09\,\mathrm{eV}$ & $<0.19\,\mathrm{eV}$ & $<0.26\,\mathrm{eV}$ \\
        $\boldsymbol{\sum m_\nu^\mathrm{Backg.}}$ & $<0.10\,\mathrm{eV}$ & $<0.20\,\mathrm{eV}$ & $<0.26\,\mathrm{eV}$ \\
        $\boldsymbol{\sum m_\nu^\mathrm{Pert.}}$ & $0.30^{+0.11}_{-0.26}\,\mathrm{eV}$ & $<0.63\,\mathrm{eV}$ & $<0.77\,\mathrm{eV}$ \\
        \bottomrule
    \end{tabular}
    \caption{Neutrino-mass limits at different confidence levels for the current CMB data. These results correspond to the posteriors shown in \cref{fig:fullSPA}. $\sum m_\nu$ refers to the standard scenario in which $\sum m_\nu^\mathrm{Backg.} = \sum m_\nu^\mathrm{Pert.}$.}
    \label{tab:resultCOB_spa}
\end{table}
\endgroup

\begingroup
\setlength{\tabcolsep}{10pt}
\renewcommand{\arraystretch}{1.8}
\begin{table}[ht]
    \centering
    \textbf{Planck + ACT + SPT + DESI DR2 BAO}
    
    \begin{tabular}{cccc}
        \toprule
        Mass type& $68\%$ {CL} & {$95\%$} {CL} & {$99\%$} {CL} \\
        \midrule
        $\boldsymbol{\sum m_\nu}$ & $<0.02\,\mathrm{eV}$ & $<0.05\,\mathrm{eV}$ & $<0.08\,\mathrm{eV}$ \\
        $\boldsymbol{\sum m_\nu^\mathrm{Backg.}}$ & $<0.03\,\mathrm{eV}$ & $<0.06\,\mathrm{eV}$ & $<0.08\,\mathrm{eV}$ \\
        $\boldsymbol{\sum m_\nu^\mathrm{Pert.}}$ & $0.33^{+0.12}_{-0.30}\,\mathrm{eV}$ & $<0.68\,\mathrm{eV}$ & $<0.81\,\mathrm{eV}$ \\
        \bottomrule
    \end{tabular}
    \caption{Neutrino-mass limits at different confidence levels for the combination of current CMB and DESI BAO data. These results correspond to the posteriors shown in \cref{fig:fullSPADESI}. $\sum m_\nu$ refers to the standard scenario in which $\sum m_\nu^\mathrm{Backg.} = \sum m_\nu^\mathrm{Pert.}$.}
    \label{tab:resultCOB_spadesi}
\end{table}
\endgroup

\begingroup
\setlength{\tabcolsep}{10pt}
\renewcommand{\arraystretch}{1.8}
\begin{table}[ht]
    \centering
    \textbf{Planck + ACT + SPT + Euclid forecast}
    
    \begin{tabular}{cccc}
        \toprule
        Mass type& $68\%$ {CL} & {$95\%$} {CL} & {$99\%$} {CL} \\
        \midrule
        $\boldsymbol{\sum m_\nu}$ & $0.076^{+0.029}_{-0.025}\,\mathrm{eV}$ & $0.076^{+0.050}_{-0.056}\,\mathrm{eV}$ & $0.076^{+0.064}_{-0.072}\,\mathrm{eV}$ \\
        $\boldsymbol{\sum m_\nu^\mathrm{Backg.}}$ & $0.076^{+0.028}_{-0.025}\,\mathrm{eV}$ & $0.076^{+0.049}_{-0.053}\,\mathrm{eV}$ & $0.076^{+0.066}_{-0.069}\,\mathrm{eV}$ \\
        $\boldsymbol{\sum m_\nu^\mathrm{Pert.}}$ & $<0.21\,\mathrm{eV}$ & $<0.37\,\mathrm{eV}$ & $<0.45\,\mathrm{eV}$ \\
        \bottomrule
    \end{tabular}
    \caption{Neutrino-mass limits at different confidence levels for the combination of CMB data and the projected Euclid $P(k)$ data assuming a $\sum m_\nu=0.1~\mathrm{eV}$ neutrino mass. $\sum m_\nu$ refers to the standard scenario in which $\sum m_\nu^\mathrm{Backg.} = \sum m_\nu^\mathrm{Pert.}$.}
    \label{tab:resultCOB_spaeuclid}
\end{table}
\endgroup

\subsection{Lensing anomaly and preference for \texorpdfstring{$\mpt \neq 0$}{mpt != 0}}

As can be seen in all our results, current CMB data, both with and without adding BAO, show a mild preference for $\mpt \neq 0$. As discussed in Ref.~\cite{Bertolez-Martinez:2024wez} (see Appendix D there for details), that preference is driven by the CMB lensing anomaly. This anomaly is driven by Planck data, but it persists when adding SPT and ACT even if at lower confidence level~\cite{SPT-3G:2025bzu}. Quantitatively, if lensing is artificially increased by a factor $A_\mathrm{L}$, the latest CMB analysis finds $A_\mathrm{L}^\mathrm{SPA}=1.052\pm0.032$~\cite{SPT-3G:2025bzu}. The situation worsens if DESI data are included, increasing the anomaly above the $3\sigma$ level.

\begin{figure*}
    \centering
    \includegraphics[width=0.85\linewidth]{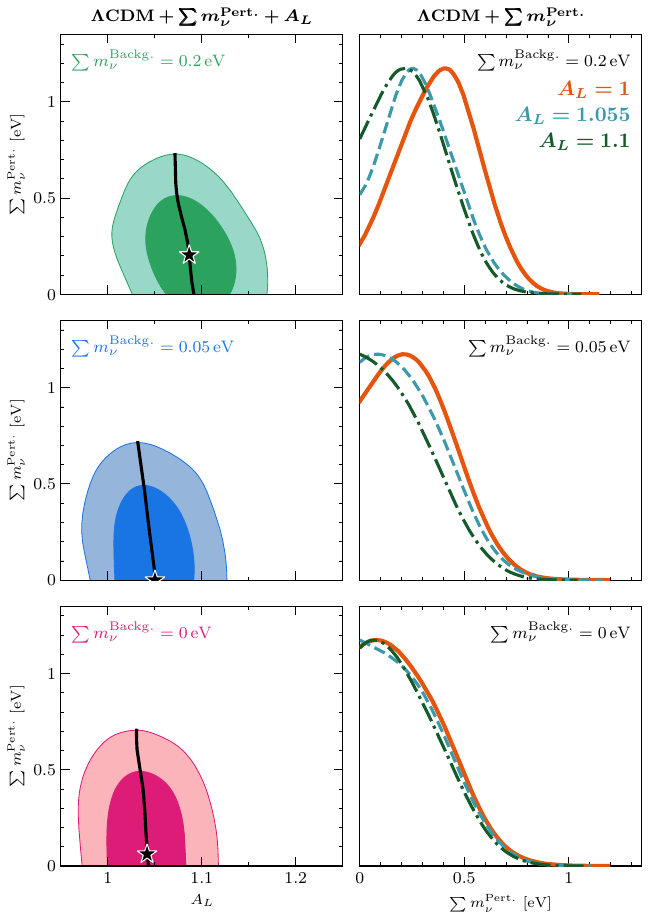}
    \caption{\textit{Left panels:} CMB $1\sigma$ and $2\sigma$ credible regions for $\sum m_\nu^\mathrm{Pert.}$ and $A_L$, fixing $\sum m_\nu^\mathrm{Backg.}$ to different values. There is a clear correlation between both parameters: for higher $A_L$, the preferred value of $\sum m_\nu^\mathrm{Pert.}$ decreases. \textit{Right panels:} 1D posterior probabilities for $\sum m_\nu^\mathrm{Pert.}$, fixing $\sum m_\nu^\mathrm{Backg.}$, shown for increased $A_L$ values. For larger $A_L$, the distribution shifts towards $\sum m_\nu^\mathrm{Pert.} = 0$.}
    \label{fig:alens}
\end{figure*}

\Cref{fig:alens} shows how the lensing anomaly is the main factor driving the non-zero value for $\mpt$. In the right panels, we repeat our analysis fixing different values of $A_\mathrm{L}$. As the panels show, if $A_\mathrm{L} \neq 1$, i.e., if the lensing anomaly is artificially removed, the preference for $\mpt \neq 0$ gets diluted. In the left panels, we include $A_\mathrm{L}$ as a free parameter, which shows the correlation between $A_\mathrm{L}$ and $\mpt$ (to aid visualization, the black line is the preferred value of $A_\mathrm{L}$ for each $\mpt$, and the star the preferred value for both at each $\mbkg$): the larger $\mpt$, the smaller the value of $A_\mathrm{L}$ preferred by data.

\end{document}